# A Code-Aware Evaluation Framework for Interleavers Under Burst Errors: Metric Taxonomy, Validation, and Parameter Provenance

**REFIK TANJU SIRMEN**

Department of Computer Technologies, Maritime Advanced Vocational School, Pîrî Reis University, 34940 Tuzla, Istanbul, Türkiye

Corresponding author: Refik Tanju Sirmen (e-mail: tsirmen@pirireis.edu.tr).

This research received no specific grant from funding agencies in the public, commercial, or not-for-profit sectors.

**ABSTRACT** Interleavers are selected to protect coded data against burst errors. Yet, the structural metrics behind that selection are rarely validated against decoded outcomes, and published design parameters are often only partially traceable. This paper proposes a code-aware framework for interleaver evaluation and validates candidate metrics against decoded outcomes of hard-decision Reed–Solomon codes, using 26 interleavers as test material. A primary campaign spans four burst regimes, fifty frame lengths, and five error densities; five further campaigns change the codeword length or correction capacity or move the error density below capacity (4.97 million trial records). Provenance tiers separate published and benchmark-supplied parameters, so a gain from the latter is not credited to the design alone. A biaxial taxonomy classifies metrics by their reliance on a channel realization and on the code. Thirty metrics, nine of them introduced here, are evaluated against six criteria and assigned verdicts ranging from recommended to discarded. Twelve are recommended, eight of them usable at design time. No reviewed metric is both design-time and capacity-aware; that class is filled by two metrics introduced here, along with the classical guaranteed burst length, computed for an arbitrary permutation. At error densities around capacity, the association verdicts largely carry over to four further codes. The design-time metric with the highest association, giniLoad (introduced here), measures the evenness of burst-induced errors across codewords and tracks the decoded outcome almost as closely as its channel-dependent counterpart without sampling an error realization. The evaluation suite and campaign data are released with provenance labels.

## I. INTRODUCTION

Interleaving, together with forward error correction (FEC), remains a basic physical-layer defense against burst errors. Interleavers are designed for current systems, from block interleavers for terrestrial broadcast [1] to memory-mapped implementations for optical links above 100 Gbit/s [2], and burst errors constrain recent Reed–Solomon (RS) designs for 6G [3] and for 5G Release 18 over Gilbert–Elliott channels [4]. Whether to disperse a burst at all has been reopened: a decoder that exploits the burst structure outperforms interleaved operation for short high-rate codes [5]. Interleaver parameters are important enough that a separate line of work recovers them from intercepted signals, either algebraically [6], [7] or with learned classifiers [8], [9]. Yet interleavers are still designed and compared using structural metrics, and whether these track the decoded error rate has, with few exceptions, not been reported. Published comparisons often disagree and cannot always be reproduced from the papers for two independent compounding reasons.

*Unpublished parameters*. Many interleaver families specify their structure fully, but their parameters only partly: standards tabulate a few block lengths, high-spread designs omit their search outputs, and some give a rule that holds only under conditions a benchmark does not meet. Evaluating them elsewhere means supplying the missing parameters, a rarely reported choice that can change the ranking. In the case documented in Section III, the supplied rule is another method's published rule, so two nominally distinct competitors become variants of one another.

*Unvalidated metrics.* Interleaver quality is usually reported through structural metrics (separation, adjacency, spread, and autocorrelation), which are deterministic and available before any simulation. With few exceptions, evidence that they track recovery has not been published, so a design optimized for them rests on an untested assumption.

The approach has three parts. A provenance audit traces the structure and parameters of each method to their sources and labels every released result with a provenance tier, so benchmark-supplied parameters are not quoted as published ones. A taxonomy classifies metrics by their reliance on a channel realization and on the code, and identifies a class with no reviewed member: design-time metrics that assess a permutation against the correction capability of the code. The evaluation suite (common length grid, four burst regimes, paired design, and correction for frame-extension dilution) is released as code. The validation then states which metrics track decoded outcomes and under what conditions.

*What the evidence covers.* The audit, tiers, taxonomy, criteria, and protocol apply to any benchmark comparing interleavers under a block code; what is measured is which metrics meet the criteria at one fully specified configuration, since varying the code during validation would confound a failure of the metric with a property of the code. The design fixes a hard-decision RS (15, 9) code and varies four burst regimes whose error runs span two orders of magnitude, fifty frame lengths, five error densities, and the methods of Table I; five further campaigns, at four further codes and below capacity, find which verdicts move (Section VIII-H).

The contribution is an evaluation framework and its validation, in four parts. The 26 methods in Table I serve as test materialI; ranking them is left to a separate study.

1) A metric suite and its taxonomy: every metric in one notation with its arguments; nine design-time metrics introduced here, six of which survive the validation; two lemmas that settle what two metrics measure; and a biaxial taxonomy separating channel knowledge from code awareness, which locates a class with no reviewed member and fills it with a rate of capacity-exceeding burst positions, the mean load beyond capacity, and the classical guaranteed burst length computed for an arbitrary permutation (Sections V, VI).

2) An empirical validation at one declared configuration, over four burst regimes and against one declared threshold, that retains, stratifies, or discards each metric on measured evidence, repeated at four further codes and below capacity to separate the verdicts that hold from those that depend on n or on the burst scale; and a structural admissibility screen, computed from the permutation alone, that separates two groups thirtyfold apart and gives the same partition at two frame lengths, where the outcome-based alternative does not (Sections III-D, VIII).

3) A provenance audit of common interleavers: whether their parameters are published, derivable, or neither, and at which lengths, with declared derivation rules for the undefined cases and the length grid they imply (Sections III, IV).

4) A released suite that regenerates every permutation and campaign number reported here, with an ordered test procedure (Section X), health checks each shown able to fail, and a reading guide with a table of joint metric readings, the last two in the Supplementary Material (Sections S4 and S12).

The approach and some metrics of [10] are restated and revised; Section II-D states what this paper adds.

## II. RELATED WORK

### *A. INTERLEAVER FAMILIES AND THEIR PARAMETERS*

Classical interleavers have few or no parameters: the block interleaver and its read-order variants (helical, diagonal, spiral) follow a matrix shape, and the convolutional interleaver [11] follows a delay-line depth, with optimality characterized in [12] and latency and memory bounds in [13]. When the code is known, the row length or branch count is set by the codeword length, as the classical burst-correction guarantees assume [11], [12], and the designs are reproducible once the shape or depth is declared. Such interleavers are still designed, as in a generic block interleaver for the second-generation terrestrial Digital Video Broadcasting (DVB-T2) and Advanced Television Systems Committee (ATSC) 3.0 standards that sets a row-crossing interval and a cyclic shift and reports the system-level block error rate [1].

Reproducibility problems begin with the high-spread turbo-code designs. The golden relative-prime (GRP) interleaver [14] sets its stride by a closed form and is reproducible at any length, as is a later golden-section construction [15]. The stride of the dithered relative-prime (DRP) interleaver [16], [17] is found by search. Its dither vectors appear in neither the paper nor the patent, and the search was not exhaustive for the larger dither windows [18]. The almost-regular permutation (ARP) [19], used in DVB-RCS [20] and in the convolutional turbo code (CTC) of IEEE 802.16, is tabulated for a fixed block length set. The standard states that no systematic method for computing the parameters is available (Section III-C).

Algebraic constructions lie between. Permutation-polynomial interleavers [21] give a construction instead of a table, but their coefficients are chosen by a criterion, and different criteria give different interleavers under one name; the dimensionality and axis order of the multi-dimensional block interleaver are likewise free and rarely stated. Recent designs declare the criterion they select against: a propagation constraint on an S-random construction [22], a circular minimum-spread constraint with a correlation criterion [23], chaotic maps with their initial conditions [24], and parameter tables for flexible [25] and configurable [26] block interleaving. Because the criterion differs between papers, a parameter set published under one does not transfer to another.

The reproducibility of a comparison thus depends on which methods it includes, invisibly in the results. We know of no prior report on this; Section III makes it explicit.

### *B. EVALUATION METRICS FOR INTERLEAVERS*

Comparisons mainly rely on structural measures computed from the permutation alone: separation and spread [27], [28], with adjacency statistics, autocorrelation summaries, and graph measures such as Laplacian energy [29]. Recent comparisons place an outcome beside them: bit error rate for random, quadratic-permutation-polynomial, and chaotic interleavers [23], short-cycle counts and a connection index next to error-rate curves [26], and burst-error reduction for a helical interleaver and a new construction [30]. At the system level, broadcast physical-layer assessments attribute mobile-channel differences to the time interleaver [31], [32].

Fewer studies evaluate the interleaver against its code. Classical designs do so analytically, sizing the interleaver such that a burst of stated length cannot defeat the decoder [11], [12]; measuring the realized error distribution across codewords, which requires a channel model and a decoder, is rarer [10]. The two kinds are seldom reported together or tested against each other.

The standing of structural metrics as proxies for recovery has thus been assumed. To our knowledge, the association of a full metric suite with a measured recovery outcome across burst regimes and against a declared retention criterion has not been reported; Section VIII reports such a test, and several metrics in common use fail it.

### *C. REPRODUCIBILITY IN BENCHMARKING*

Vandewalle et al. [33] argued that a signal-processing publication should come with its code and data and proposed a six-level reproducibility scale. For simulation studies, independent reproduction remains rare [34]. In computational science, the transparency of the artifacts is the basis for trusting a result [35]; research software has principles for identifiers, metadata, and licensing [36]. Released code can still fail to reproduce a comparison because the parameters its authors chose for the competing methods are indistinguishable from published ones; provenance labeling closes this gap at the cost of one column in the method table. The same holds for data: an audit of seven public driving datasets found that none documents producing its pose and speed channels independently, so their agreement validates neither [37]. Metric validation has no direct analog there: reproducibility asks whether a number can be obtained again, and validation asks whether it tracks the outcome it stands for.

### *D. RELATION TO PRIOR WORK*

Interleaver quality is reported through structural measures of the permutation and, less often, through the realized distribution of errors across codewords (Section II-B); the a priori / a posteriori distinction is in common use. This paper states both in one notation, adds the code-awareness axis, and validates every metric against a declared objective at six hard-decision RS configurations, with 26 interleavers as test material. Burst attributes are classified in three lines of work: coding theory by length, with the codes, interleaved codes among them, that correct it [38]; channel modeling by the statistics of channels with memory, commonly the Gilbert–Elliott model [39], [40], whose parameters [41] tie to measurable error statistics; and interleaver design by geometry, from runs to multidimensional clusters, with the depth or array that disperses it [11], [12], [42]. Analyses of interleaved codes on burst channels derive the performance of a given code, channel, and depth [43], [44]. Instead, this paper asks which property of the permutation is associated with the decoded outcome before a channel realization is sampled; the attributes such a question must fix are listed with the protocol (Section X).

Building on [10], where they were proposed for a matrix interleaver, this paper restates the a priori/a posteriori axis and its vocabulary, the dilution correction, the floored recovery term, and several spreading and capacity metrics (Section VI-A). It adds the code-awareness axis and its vacant cell, the seven design-time load statistics (Section VI-G), the classical guarantee [11], [12] computed for an arbitrary permutation as the guaranteed burst length (Section VI-D), the provenance tiers, and the validation, which [10] did not undertake. Section VI is self-contained and is the reference for the suite.

## III. PARAMETER PROVENANCE

This section audits whether each method is the method its name claims: where its structure comes from and where its parameters come from.

### *A. STRUCTURE AND PARAMETER PROVENANCE*

A published interleaver family is a structure and a parameter set. The structure is usually fully specified; the parameters may be a table for a few lengths, a rule, an unprinted search result, or absent, and a benchmark run outside the published table must supply them. If the supplied rule is another method’s published rule, the two become variants of one another, with no sign in the results: in the code audited here, the ARP step parameter carried the golden-section rule of GRP [14], making ARP a dithered golden-section interleaver beside the golden-section interleaver itself.

Therefore, each method is assigned to one of three provenance tiers, and every released result carries its tier.

TABLE I
PROVENANCE TIER OF EVERY METHOD USED TO GENERATE THE OUTCOMES

| Method | Structure source | Parameter source | Tier |
| --- | --- | --- | --- |
| block, matrix, snake | classical row/column | near-square factorization of N; coprime factors and a padding penalty for matrix—benchmark-declared default | BD |
| helical, helicalScan | Berlekamp and Tong [45]; Ramsey [12] | near-square geometry (helical as matrix; helicalScan $\lfloor\sqrt{N}\rfloor$ rows, $\lceil N/\text{rows}\rceil$ columns) and helix step 1—benchmark-declared default | BD |
| diagonal, spiral | the block interleaver’s classical read-out orders [11], [12] | near-square geometry (spiral as matrix; diagonal the squarest factorization of the first length ≥ N that has one)—benchmark-declared default | BD |
| latinSquare | Latin square | order $\lceil\sqrt{N}\rceil$, pruned to N; column c the identity cyclically shifted by −1, +1, −2, +2, … for c = 2, 3, …—benchmark-declared default | BD |
| goldenRP | Crozier et al. [14] | $c = N(g^m+j)/r$ with m = 1, j = 0, r = 1, nearest coprime—one value within the range of [14], $0 < \lvert m\rvert < 10$ | BD |
| srandom | Divsalar and Pollara [46]; Dolinar and Divsalar [47] | $S = \lfloor\sqrt{(N/2)}\rfloor - 1$ under the published bound; seeded rejection search | BD |
| prime | exponential (Welch–Costas) permutation [28] | smallest primitive root—benchmark-declared default | BD |
| convolutional | Forney [11] | M = largest divisor of N at most $\sqrt{N}$; D = 1, after Ramsey [12] and Forney [11]—declared rule | BD |
| blockCM | block interleaver, one codeword per row, read by columns (Ramsey [12], Forney [11]) | row length n = 15, so K = N/n rows—follows from the code | PR |
| convCM | convolutional interleaver of Ramsey [12] and Forney [11], one branch per code symbol | n = 15 branches, delay step $D = \max(1, \lfloor K/15\rfloor)$—declared rule | BD |
| turbo (QPP) | Sun and Takeshita [21] | 3GPP TS 36.212 [48] values where tabulated (9 of 50 common-grid lengths); elsewhere the smallest admissible (f1 > 1, f2)—declared | BD |
| random | uniform random | none (null reference, Section X) | PR |
| S | row–column matrix with adjacent row and column exchanges [10] | minimum-sum (squarest) factorization of N, or of N + 1 when N is prime—published rule [10] | PR |
| chaotic | chaotic interleaver of Zhang et al. [49] | logistic map with r = 3.9, $x_0 = 0.5$, and a 1000-iterate burn-in—declared; see Section III-C | BD |
| arp | Berrou et al. [19]; [20], [50] | published table at eight of our lengths; refused elsewhere | PV |
| drp | Crozier and Guinand [16], [17] | no dithers published at our lengths—re-searched | BD |
| multi-D block | d-dimensional block interleaver, after the Ramsey–Forney line [11], [12] | d = 3, axis reversal—declared | BD |
| algebraic | permutation polynomial [21] | spread criterion of [21], with the search truncated at 20,000 candidate pairs and spread measured over a window of 16—declared | BD |
| hierarchical | two-stage block interleaver: a full-frame block stage composed with a stride scramble inside each sub-block, after the Ramsey–Forney line [11], [12] | near-square outer geometry; inner stride the smallest value at least 2 coprime to the sub-block length—declared, and the composition is the benchmark’s | BD |
| time | OFDM time-domain interleaver: the symbol axis of the subcarrier × symbol grid, which DVB-T2 interleaves separately from the frequency axis [51] | grid with more subcarriers than symbols; subcarrier-dependent cyclic delay of depth 1, the plain diagonal read—declared, and not the row–column rule of [51] | BD |
| freqDeterm | OFDM frequency interleaver: the subcarrier axis of the same grid [51] | stride the smallest value at least 2 coprime to the subcarrier count, rotated by the symbol index—declared, and not the symbol-parity permutations of [51] | BD |
| freqRandom | OFDM frequency interleaving [51] | no permutation parameter; subcarrier order drawn per frame from a declared seed. Grid rule as freqDeterm | BD |

Rows group methods by family; per-grid method counts are in Section VII-B. Where no single publication defines a family (row and column orders, the Latin square, the uniform random reference), the source names the family. convCM fixes one branch per code symbol; the generic convolutional entry is a length-dependent branch count; turbo and algebraic are quadratic permutation polynomials under different criteria and coincide at no length; matrix and block, and helical and convolutional, are inverse pairs, and a permutation and its inverse are distinct interleavers. Two rules give the same permutation at some lengths: helicalScan and time at 10 of the 44 common-support lengths, and at n = 31 and 24 also block and blockCM, and convolutional and convCM; below the common support, algebraic coincides with drp at four lengths and with goldenRP at one, lengths not analyzed. Leaving either member of such a pair out is among the checks of Sections VIII-F and S8.

## *B. PROVENANCE TIERS*

The tiers are named, not numbered, because they grade the parameter evidence by length and not the method.

*PR: Published Rule or no free parameter.* The method has no free parameter, or its parameter follows a closed-form rule stated in the source (parameter-source column in Table I). A PR result is one for the published method. A default that the benchmark declares (e.g., the near-square matrix factorization or the smallest primitive root) is outcome-independent and reproducible but stated by no source, so it is BD.

*BD: Benchmark-Derived parameters.* The structure is from the literature, but the parameter values at the tested lengths are generated by the benchmark: by repeating a published search, by a benchmark rule or default, or by a choice within a published range. BD results are reported separately from PR, with their derivation.

*PV: Published Values.* A standardized table covers the length and is used as tabulated; a PV result carries that label wherever quoted. A method may be PV at some lengths and BD at others (turbo, Table I) and is then labeled BD in any statement pooled over lengths. PV carries the strongest evidence, since no part of a published table originates with this study; PR the next, since the value follows from the source; BD the weakest. A tier states how well the origin of a value is documented, not that the value suits this code and channel.

Methods are named by their identifiers in the released code: goldenRP is GRP, srandom is the S-random interleaver, turbo is the quadratic permutation polynomial (QPP) interleaver, multiDim is the multi-dimensional block interleaver, and freqDeterm and freqRandom are deterministic and randomly ordered frequency interleavers of orthogonal frequency-division multiplexing (OFDM). Table I gives the assignments.

### *C. AUDIT CASES: ARP, DRP, AND A CHAOTIC MAP*

*ARP.* The almost regular permutation is published in full, identically in IEEE 802.16 CTC [50] and DVB-RCS [20]. It is defined only for $N \equiv 0 \pmod 4$ [20], and its authors state that no systematic way exists to calculate its parameters [19]. Of the 17 block sizes tabulated in [50], 8 are multiples of 15 and lie on the common grid (120, 180, 240, 480, 960, 1440, 1920, 2400). They are ARP’s PV lengths and form the standards grid of Section VII-A. At $N = 120$ and 180, the tabulated offsets vanish, collapsing the map to an undithered relative-prime interleaver, a property of the table, not of the implementation. None of the 12 block sizes in [20] is a multiple of 15. A derived ARP was excluded on measurement: under the published constraints [19], [50], the offsets that maximize the minimum spatial distance of [19] are (0, 0, 0) at 11 of the 17 tabulated lengths, which would enter a second relative-prime interleaver under a standard’s name (Section S5). Therefore, ARP runs only at its eight published lengths in the four sweeps on the standards grid; elsewhere, the implementation returns an error.

*DRP***.** The dithered relative-prime structure is published [16], [17], but no dither vectors exist for our lengths, and [18] reports a non-exhaustive search over the largest dither window. Its stride, constrained only by $\gcd(p, K) = 1$, is optimized per length [16]; it is not golden, since a golden stride would make it a dithered GRP, the contamination of Section III-A. Therefore, DRP has no PV coverage: its published procedure is re-run with its own criterion, the spread $S_{new}$ of [27] (Section S7), with the search settings of Section S5, and it is labeled BD.

*A dependence that survives the rules.* The chaotic interleaver of [49] fixes no seed, map parameter, or burn-in. The implementation uses the logistic map with $r = 3.9$, $x_0 = 0.5$, and a 1000-iterate burn-in, the benchmark’s choices, so the method is BD. Its orbit of length N is a prefix of the orbit at any longer N, so permutations are nested across lengths; observations at different N are not independent, and across-length confidence intervals are qualified accordingly.

A provenance label determines how a result may be cited. A DRP result applies to the DRP structure with stride and dither re-searched here, not to the published method; a tabulated ARP result is attributable to the published method at its eight lengths. Labels accompany every per-method result (Section VII). The tier governs attribution, not test validity: Section VIII tests metrics on permutations, regardless of the origin of their parameters.

### *D. THE STRUCTURAL DOMAIN OF A METHOD*

Provenance asks where a method’s structure and parameters come from. A second question is for which failure mode it was designed. A benchmark that does not state the failure mode it injects may rank methods on a task some were not designed for, with no sign in the results: the method yields a valid permutation, passes every check, and scores near zero. The scope of this suite is defined by three conditions: S1, the impairment is a burst contiguous in transmission order; S2, a single interleaving stage; S3, one block FEC code of known $(n, t)$ with a defined error unit. Two admissibility conditions, decidable from the definition of a method before simulation, follow: A1 (from S1 and S2), $\pi$ must be able to carry a symbol across the frame; A2 (from S3), it must act on the error unit of the code. Section S1.1 gives the full screen, with the responses to a structural difference between methods (Table S2).

A1 is checked in one pass over $\pi$: the frame is split into the finest partition of consecutive $\pi$-invariant ranges, and A1 fails when the widest range is below one-quarter of the frame. At $N = 1200$, two of the 25 methods defined there fail it (Table S1): freqDeterm and freqRandom move a symbol by at most 3.3% of the frame because the shared implementation permutes within each OFDM symbol. Frequency interleavers are confined by design; they address frequency-selective fading and are deployed with a time interleaver [51]. Worst-case load does not separate them from frame-spanning methods (Fig. 1), whereas the widest block separates the two groups by a factor of thirty and gives the same partition at $N = 1200$ and 1440. A2 excludes bit interleavers under a symbol-oriented code, which the suite would rank in reverse; the method field contains none.

A method failing A1 or A2 is kept and declared out of scope: its results are released under that heading, neither ranked nor dropped. The scope does not remove the worst scorers, since several in-scope methods trail the random interleaver in the Resilience–Efficiency Score (RES) of Section VI-B by more than the two frequency interleavers do. Admitting them is not a conservative error, because two out-of-population methods are influential points whose effect has no sign (Section VIII-F); admissibility is therefore settled from the structure before the campaign.

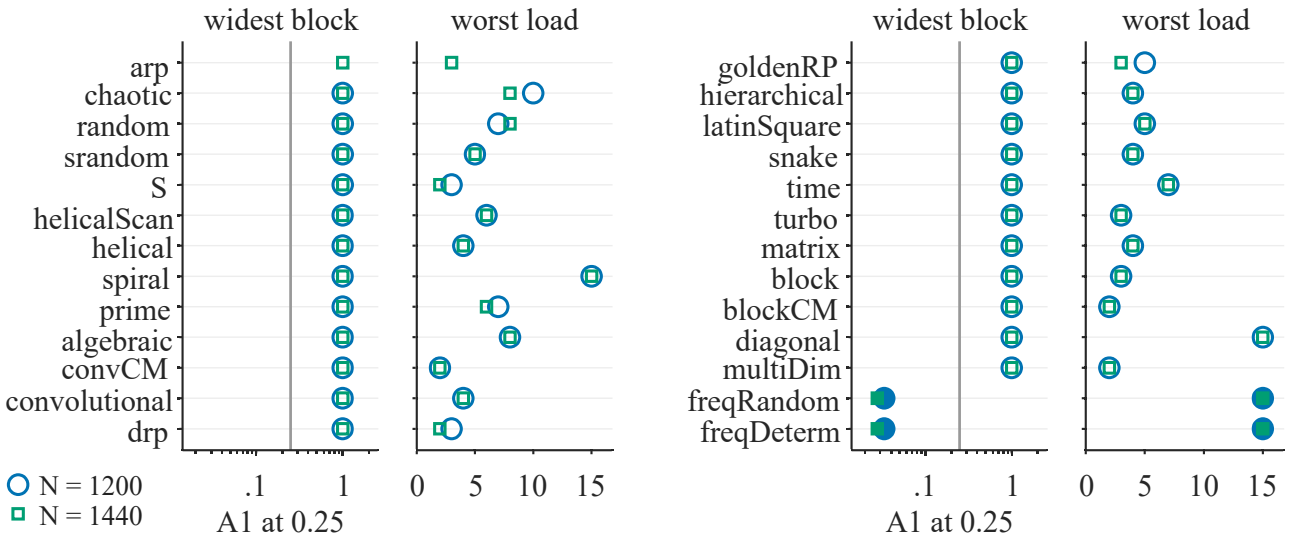

FIGURE 1. Widest closed block (log axis) and worst codeword load under a burst of 8n, per method at N = 1200 and 1440, in two side-by-side panels ordered by the widest block. The load does not separate the two confined methods from full-frame ones.

## IV. PROVENANCE-GOVERNED IMPLEMENTATION

The audit identifies what each method should be; the rules below bring the implementations into agreement with it.

1) *The primary source governs:* a standard prevails over a survey; between a patent and a paper by the same authors, the more specific prevails, and the discrepancy is recorded.

2) *No undeclared parameter choice*: a published value at a length is used; otherwise, a published rule is declared; otherwise, the published search is repeated under its published criterion, and every remaining choice is declared and labeled BD. Failing all three, the method is not run at that length.

3) A method is not run outside its domain: ARP refuses lengths with $N \not\equiv 0 \pmod 4$ instead of producing a permutation there. Silently extending a domain is a common way for a benchmark to compare something other than what it names.

4) *Every declared rule is machine-readable and shipped:* the rules of Table I and the reconstructions of Sections III-C and S5 are in the released code, so every permutation can be regenerated.

No rule was chosen for its effect on results. Before simulation, every implementation is verified at each grid length: the permutation is a bijection, the deinterleaver inverts it, and the dimensions and parameters used are read back from its metadata; methods with published parameters are compared against the published values. The per-method changes the audit required are listed with the released code (Section VII). Verifying first bounds the cost of an error, which, after a multi-hour campaign, would surface as a plausible ranking.

## V. EVALUATION APPROACH AND METRIC TAXONOMY

### A. INTERLEAVER QUALITY AND METRIC PROXIES

Definition 1 (interleaver quality): For a frame of N symbols over a channel producing bursts with a declared length distribution and arrival process, the quality of an interleaver is the pair (gain, cost). The gain is the reduction in decoded error rate relative to the same system without interleaving. The cost has two incommensurable components: bandwidth cost (the rate cost of any frame extension) and construction cost (the time to build and to apply the permutation).

The definition is instantiated for a block code of length n correcting t symbol errors. The gain is a property of $\pi$ composed with the blocking of the code and with the burst process, neither chosen by the method: a $\pi$ that keeps every codeword within capacity at one (n, t, B) can overload codewords at every start position under another (Table S1), so $\pi$ is evaluated jointly with (n, t) and a declared burst model. Holding these fixed across methods, as the paired design of Section VII-C does, makes a difference between methods attributable to $\pi$.

Gain and cost are reported separately because a composite orders methods without explaining the order. The bandwidth cost enters the composite of Section VI-B through the bandwidth efficiency (BE); the construction cost is measured in Section IX and enters no composite, since summing a rate cost and a construction time assumes an exchange rate this paper does not claim to know.

A metric is evaluated as a proxy for the benchmark objective, the composite Resilience–Efficiency Score (RES) of Section VI-B, and separately for its association with recovery alone, the Contribution Ratio (CR). Structural metrics are used because they are cheaper than a campaign or available where none has been run, so a metric is judged by the information it consumes, settled by its definition, and by how closely it tracks its target. Beyond $\pi$, a metric can take the codeword length n, the correction capacity t, and a realized error pattern e, the positions corrupted in one frame. $M(\pi)$ is code-agnostic, $M(\pi, n)$ n-aware, and $M(\pi, n, t)$ (n, t)-aware, all three a priori; a metric that takes e is a posteriori at the same three levels. A declared burst length B does not change the class, so membership follows from the argument set of each definition in Section VI.

### B. AXIS 1—CHANNEL KNOWLEDGE

A priori (deterministic design metrics). Computed from $\pi$ and, for the code-aware classes, the declared code and burst parameters, before any transmission: available at design time, exactly reproducible, free of Monte Carlo variance, comparable across frame lengths, and blind to where errors land.

*A posteriori (stochastic performance metrics).* Computed from a realized error pattern, they describe what the interleaver did to an actual burst, need a channel model, and carry sampling variance. The axis and its vocabulary are defined in [10].

### C. AXIS 2—CODE AWARENESS

A metric may be blind to the code, know only how the frame is partitioned, or also know how much error each partition can absorb.

*Code-agnostic.* Uses $\pi$ only and measures dispersion abstractly (separation and adjacency statistics, autocorrelations, graph complexity). As the only level at which interleavers compare without fixing a code, it dominates the classical literature.

*n-aware.* Uses the codeword partition, so the metric can express that dispersion helps only insofar as it moves errors across codeword boundaries.

*(n,t)-aware.* Also uses the correction capacity. Only here can a metric express failure, a codeword receiving more than t errors; below it, a metric reports dispersion but not sufficiency.

The common assumption that better dispersion implies better recovery is tested in Section VIII-E. The classes overlap, so a level is not a verdict on an individual metric; what differs between classes is their ceiling.

### D. THE GRID

Crossing the two axes places every metric in one cell (Fig. 2), which shows two things a binary taxonomy does not. Design-time criteria in the literature know something of the code: permutation-polynomial and high-spread designs select against distance properties evaluated before transmission [21], [27], [28], but no spread criterion uses t, which separates dispersion from sufficiency, since errors may be widely dispersed without every codeword surviving. The classical burst-correction guarantees come closest: a depth-I block interleaver with a t-error-correcting code corrects bursts of up to about $I \cdot t$ symbols [11]. Optimum and cluster-error interleavers target the same worst case [12], [42], and standard-size interleavers by code capacity, as DVB-S does with I = 12 branches and RS (204, 188) [52]. Both constructions are included for RS (15, 9) as blockCM and convCM (Table I), but such guarantees apply to specific structures and to the single worst-case burst.

overT (Section VI-G) generalizes that condition to an arbitrary permutation. Analytic work predicts the decoded error rate of an interleaved code from a Gilbert–Elliott model and the depth [40], [43] and bounds it from below by counting the single bursts that put more than t errors into one codeword, each start weighted by the channel [44]. The load statistics of Section VI-G are their degenerate case, with one burst length and no probability attached. To our knowledge, no metric reviewed here (30 in Section VIII) evaluates arbitrary permutations by the distribution of per-codeword loads relative to t without sampling a realization.

*increasing code knowledge* →

| | code-agnostic | n-aware | (n,t)-aware |
| --- | --- | --- | --- |
| **a priori** (no realization) | $\eta_{\text{sep}}$, $\text{sep}_{\text{min}}$, $\text{adj}_{\text{min}}$, $\text{adj}^*_{\text{CV}}$, APSR, $S_{\text{factor}}$, LE, $\gamma$, $\text{adj}^*_{\gamma}$, $S_{\text{new}}$, $\Lambda_S$, $S_{\text{avg}}$, $S_{\text{ach}}$, $\alpha_{\text{He}}$, $\beta_{\text{He}}$ | $S_{\text{sf}}$, $\text{giniLoad}^*$, $\text{meanMaxCW}^*$, $\text{maxErrCW}^*$, $\text{cvLoad}^*$, $\text{esLoad}^*$ | $\text{overT}^*$, $\text{excessLoad}^*$, $B_{\text{guar}}$ |
| **a posteriori** (realization) | (none) | $\eta_{\text{ES}}$, $\Delta_{\text{BS}}$, $\Delta_G$ | $S_{\text{ECC}}$, $U_{\text{ECC}}$, $V_{\text{ECC}}$ |

FIGURE 2. The metric suite on two information axes: whether a metric needs a sampled channel realization (rows) and how much of the code it knows (columns: nothing, n, or n and t). Membership follows the argument sets of Section V-A; the a posteriori, code-agnostic cell is empty. The nine metrics introduced here are marked with ‘*’.

## *E. WHAT MAKES A METRIC USABLE*

The grid states what a metric consumes; the criteria below state whether it aligns with the benchmark objective.

A metric M is STAGE-USABLE if it meets the criteria that apply where it is read: C1 and C3a for a design-time metric, C3b in place of C3a for one that consumes a channel realization, and C2, C4, C5, and C6 for both. The criteria are:

*C1: Availability.* M is computable from what the designer holds before deployment: $\pi$, (n, t), and at most a declared burst length $\hat{B}$.

C2: Within-length rank association with the objective. $|\rho(M, RES)| \geq \theta$, by Spearman correlation across methods at fixed N, in at least three quarters of the conditions. The correlation is taken within length because a designer ranks methods at fixed N, and a pooled correlation lets a trend with N pass for discrimination; C2 measures association, not out-of-sample prediction. Association with recovery alone, against CR, is reported in Section VIII-F.

*C3a: Determinism.* M is a deterministic function of its declared inputs ($\pi$, code parameters, declared burst length) and of no sampled realization, which follows from its argument set. The two families that redraw $\pi$ on every frame are held to C3a for a fixed $\pi$; their method-level variability appears as a large but finite D.

*C3b: Realization stability.* A nondeterministic metric must separate methods from one realization. With $M(m, \ell, \nu, r)$ the metric for method m at length $\ell$ and noise level $\nu$ on realization r, the discrimination ratio

$$D = \frac{\text{mean}_{l,\nu}\left[\text{Var}_m\left(\text{E}_r[M]\right)\right]}{\text{mean}_{m,l,\nu}\left[\text{Var}_r(M)\right]} \tag{1}$$

is the between-method variance of the cell means over the within-cell variance across realizations, each averaged over cells. C3b holds operationally when $D > 1$; below one, the metric moves more between draws than between methods. D is descriptive: it establishes neither that one realization separates a given pair of methods nor the cause of an invariance, which matters for $U_{ECC}$. Deterministic metrics have unbounded D.

*Estimation of D.* Variances are unbiased sample variances. The within-cell term is the variance over the 35 realizations of a (method, length, noise) cell, averaged over cells; $\pi$ is fixed within a cell, so it carries channel variability alone. The between-method term is the variance over methods of the (method, length) means, pooling the five noise bins, averaged over lengths. An absent cell enters neither term. D is computed per condition and reported as its median over the eight.

*C4: Regime robustness.* M keeps its sign in every burst regime; clearing $\theta$ in every regime is the stricter pass count reported with the validation.

*C5: Length robustness.* The interquartile range (IQR) of the per-length correlations forming the C2 average is at most 0.15. An average of 0.40 from lengths scattered between −0.3 and +0.9 is a different claim from one with every length near 0.40, and only the second licenses use at an untested length.

*C6: Evaluation cost.* M is computable in time linear or near-linear in N, so it can be used inside a design search; this is the cost of computing M at a fixed code, not the construction cost of Definition 1.

C1 and C3a are read off the definition, C2, C3b, C4 and C5 are measured in Section VIII, and C6 follows from the cost analysis. The set is not claimed to be complete.

*Selection and roles.* No criterion is comparative, so one cell of Fig. 2 can hold several stage-usable metrics, each in one of three roles.

• The PRIMARY metric of a cell is its stage-usable member with the highest within-length association; it drives the design.

• A CORROBORATING metric summarizes the same construct differently (a mean against a minimum, a Gini coefficient G against a coefficient of variation): agreement adds no evidence, and disagreement signals that the primary metric is read outside the regime it was validated in.

• A COMPLEMENTARY metric expresses what the primary cannot at any association: dispersion reports evenness, sufficiency whether a codeword exceeds t, and a permutation can load every codeword identically and still put all of them over t. It is reported beside the primary, whatever its association. The suite has two such pairs: giniLoad with excessLoad at design time and $\Delta_G$ with $S_{ECC}$ after a campaign.

C2 and C3b are separate: C2 is evaluated on method means at a fixed length, where a design is chosen, and C3b on a single realization. A metric can pass the first and fail the second (Section VIII-B), so a correlation over raw trial records alone can discard a metric that satisfies C2.

No reviewed metric occupies the a priori (n,t)-aware cell, whose members alone satisfy C1 and C3a while using t. overT, excessLoad (Section VI-G), and $B_{guar}$ (Section VI-D) fill it by evaluating every burst start analytically, so C3a holds by construction and a sliding window keeps the sweep linear in N (C6). The extremal summaries, the worst start and the fraction of starts that defeat the code, discard the shape of the load distribution, so the suite also carries three summaries of the whole distribution (Section VI-G). Of the capacity-aware metrics, overT records whether some codeword exceeds t, excessLoad by how much, and $B_{guar}$ the longest burst for which none does.

### *F. HYPOTHESES*

Three hypotheses follow the taxonomy and organize the validation in Section VIII.

*P1.* The information a metric consumes bounds its association with the objective, and alignment with the failure mechanism decides whether it approaches that bound: at equal information, a metric that proxies what the channel punishes outperforms one that measures a structurally appealing but unrelated property.

*P2.* Distributional summaries of the per-codeword load outperform extremal ones because a codeword fails on its own error count, and a single worst case discriminates poorly between methods with similar worst cases.

*P3.* The design-time load statistics of Section VI-G achieve a within-length association comparable to the a posteriori metrics, as the exhaustive evaluation recovers, in aggregate, what a channel realization provides in a sample. P3 is the strongest claim and the most likely to fail: a metric that sees no realization would rank interleavers as well as one that does.

### *G. EXTERNAL VALIDITY*

The results carry over to another configuration to different degrees. The classification carries over unchanged because the class of a metric follows from the arguments of its definition, not from the code at which it is measured. The definitions carry over wherever their premise holds, that the number of errors in a codeword decides whether it fails, as under bounded-distance decoding of any block code of known (n, t); under soft-decision decoding it fails (Section IX).

The criteria and the protocol carry over as stated. The measured quantities (association strengths, verdicts, preferred burst lengths) belong to the configuration of Section VII and are re-estimated with the released suite before a verdict is quoted elsewhere; Section VIII-H measures how far they move, and Table S5 lists the attributes whose change requires re-estimation.

## VI. THE METRIC SUITE: DEFINITIONS

### *A. NOTATION, DIRECTION, AND DISTANCE*

Table II fixes the notation used throughout.

A permutation reads as gather ($\pi(i)$ is the source index placed at destination i) or as scatter ($\pi(i)$ is the destination of source i). The two are inverses, and a formula written for one and evaluated on the other returns a different number without failing. The suite uses gather throughout, as the reference implementation does (the interleaved frame is original($\pi$)), and writes $\pi^{-1}$ where the other direction is needed. Every distance is linear, $|a - b|$; a circular distance would make the first and last symbols of a block frame adjacent. A worked example is given in Section S7.

TABLE II
NOTATION USED THROUGHOUT THIS PAPER

| Symbol | Meaning |
|---|---|
| N | frame length in symbols after encoding |
| $\pi$ | the permutation, in gather form: $\pi(i)$ is the SOURCE index of the symbol placed at destination i, so interleaved(i) = original($\pi(i)$) |
| $\pi^{-1}$ | the scatter form: $\pi^{-1}(v)$ is the destination index of the symbol from source position v |
| n | codeword length of the FEC in symbols |
| t | symbol correction capacity per codeword |
| $\tau$ | normalized correction capacity, $\tau = t / n$ |
| K | number of codewords in the frame, $K = N / n$ |
| B | burst length in symbols |
| $\nu$ | target error density of a trial, as a fraction of the transmitted symbols |
| DER, $DER_{no\text{-}int}$ | decoded symbol error rate over the message symbols of a frame, with and without interleaving |
| D | discrimination ratio of a metric, (1); the delay step of the convolutional interleaver in Table I follows [11] and is unrelated |
| $e_k$ | number of erroneous symbols in codeword k after deinterleaving |
| $K_{err}$ | number of codewords containing at least one error |

L denotes the matrix row count and enters no metric definition. The metrics of [10] ($S_{sf}$, $\eta_{sep}$, $adj_{min}$, $\eta_{ES}$, $\Delta_{BS}$, $\Delta_G$, $S_{ECC}$, $U_{ECC}$, $V_{ECC}$, the indicators CR, BE, RES, and the factor $C_{NN}$) are restated in this notation, and $S_{factor}$ and the autocorrelation peak-to-sidelobe ratio (APSR) from [10] are defined here. $\gamma$ [28] and $S_{new}$ [27] keep their definitions, while Laplacian energy (LE) [29] and $B_{guar}$ [11], [12] depart from them as stated. The remaining metrics keep the identifiers under which they are released as code.

### *B. KEY PERFORMANCE INDICATORS*

*Contribution Ratio (CR).* The relative improvement in the decoded error rate (DER) over an uninterleaved baseline, DER being the symbol error rate over the message symbols of a frame after decoding (a codeword the decoder cannot correct keeps its errors).

$$\mathrm{CR} = \max\left\{0, C_{\mathrm{NN}} \cdot \left(1 - \frac{\mathrm{DER}}{\mathrm{DER}_{\text{no-int}}}\right)\right\},$$

$$C_{\mathrm{NN}} = \frac{\mathrm{Noise}_{\mathrm{actual}}}{\mathrm{Noise}_{\mathrm{target}}} \tag{2}$$

A method that pads or extends the frame spreads the error count over more symbols and appears better than it is, a dilution effect (termed survivorship bias in [10]) that the Noise Normalization Coefficient $C_{NN}$ corrects by rescaling to the noise actually applied. $C_{NN}$ multiplies the whole recovery credit in (2), so a method that hands a lower error density keeps a proportionally smaller share; applied to the error ratio alone, it would reverse the sign of the correction and reward padding. CR is floored at zero, so a frame decoded worse than without interleaving records no gain (Sections VIII-F, IX).

$Noise_{\mathrm{actual}}$ is a density, and the dilution is a density effect. The burst mask is generated at the encoded length and zero-extended, so every method in a trial receives the same number E of corrupted symbols, and $\mathrm{Noise}_{\mathrm{actual}} = E / N_{\mathrm{interleaved}}$ divides that count by the extended length.

*Lemma 1. Within one trial, $C_{NN,j} = BE_j \cdot \kappa$ for every method j, where $\kappa = E / (Noise_{target} \cdot N_{original})$ is held constant across all methods. The shared mask fixes E, so $Noise_{actual,j} = E / N_{interleaved,j}$ and $C_{NN,j} = (N_{original} / N_{interleaved,j}) \cdot E / (Noise_{target} \cdot N_{original})$, whose first factor is $BE_j$ by (3).*

*Two consequences follow.* Within a trial, the ratio of the $C_{NN}$ of two methods is the ratio of their bandwidth efficiencies, so against a method that does not extend the frame, the correction is the dilution alone. The factor $\kappa$, the realized-to-target density of the trial, multiplies the CR of every method alike and bears only on statements read across noise levels; BE charges the rate separately (4). The clean region, a zero-extended mask left at the end of an extended frame, is charged back by $C_{NN}$ to within one symbol (Section S7).

*Bandwidth Efficiency (BE).* The information ratio of the transmission after padding or extension; 1 without overhead.

$$\mathrm{BE} = \frac{N_{\mathrm{original}}}{N_{\mathrm{interleaved}}} \tag{3}$$

*Resilience–Efficiency Score (RES).* A composite of the conflicting objectives CR and BE, both z-standardized before they are combined:

$$\mathrm{RES} = w_{\mathrm{CR}} \mathrm{CR}_z + w_{\mathrm{BE}} \mathrm{BE}_z \tag{4}$$

with $\mathrm{CR}_z = (\mathrm{CR} - \mu_{\mathrm{CR}}) / \sigma_{\mathrm{CR}}$ and $\mathrm{BE}_z$ likewise, as defined in [10]. The weights are (0.5, 0.5) throughout, so RES favors no method; an application may weight resilience and efficiency by its own needs, which this paper does not do. RES is the reference against which the metrics are validated; the product BE × CR is also reported, for continuity with [10].

### C. A PRIORI, CODE-AGNOSTIC METRICS

Computed from $\pi$ alone at design time, and comparable across frame lengths without fixing a code.

*Separation Efficiency ($\eta_{sep}$).* The mean separation, normalized by $(N - 1)/2$, the value alternating permutations attain:

$$\eta_{\mathrm{sep}} = \frac{\mu_{\mathrm{sep}}}{(N-1)/2},$$

$$\mu_{\mathrm{sep}} = \frac{1}{N-1} \sum_{v=1}^{N-1} \left|\pi^{-1}(v+1) - \pi^{-1}(v)\right| \tag{5}$$

$\mu_{\mathrm{sep}}$ is bounded by $(\lfloor N^2/2 \rfloor - 1) / (N - 1)$, about two parts in $N - 1$ above the normalizer, so $\eta_{\mathrm{sep}}$ can marginally exceed 1 near perfect alternation; the implementation folds it back as $\min(\eta_{\mathrm{sep}}, 2 - \eta_{\mathrm{sep}})$, which affects 1.8% of trials and moves the association of Table III by 0.0001.

*Separation Minimum ($sep_{\min}$).* The worst-case counterpart of (5): the smallest distance, anywhere in the frame, between the destinations of two consecutive source symbols.

$$\mathrm{sep}_{\min} = \frac{\min\limits_{1 \le v \le N-1} \left|\pi^{-1}(v+1) - \pi^{-1}(v)\right|}{N-1} \tag{6}$$

$\eta_{\mathrm{sep}}$ [10] and $\mathrm{sep}_{\min}$ summarize the same separations by their mean and their minimum, an instance of the mean-against-extremum contrast that recurs in the suite. The minimum is the old spread of [27] at span 2, taken over $\pi^{-1}$ and divided by $N - 1$; taken over $\pi$, the same quantity gives (7).

*Adjacency Minimum ($adj_{\min}$).* The normalized global minimum original-index difference between symbols that end up adjacent:

$$\mathrm{adj}_{\min} = \min_{1 \le i \le N-1} \left|\pi(i+1) - \pi(i)\right| / (N-1) \tag{7}$$

A high $\mathrm{adj}_{\min}$ guarantees that no two adjacent transmitted symbols were originally close. (5) is taken over source values and measured in destination positions, and (7) is over destination positions and measured in source indices.

*Adjacency Coefficient of Variation ($adj_{\mathrm{CV}}$).* The ratio of the standard deviation to the mean of the adjacent jumps of (7) is the irregularity of the local mapping.

$$\mathrm{adj}_{\mathrm{CV}} = \sigma_{\mathrm{adj}} / \mu_{\mathrm{adj}} \tag{8}$$

*Spread Factor ($S_{\mathrm{factor}}$).* The definition of [10] is evaluated as a Euclidean (L2) distance in the permutation plot, distinct from the L1 spread of [27]: each symbol is placed at $(v, \pi^{-1}(v))$, and the metric is the minimum distance between two such points (9), a worst-case clustering guarantee computed exactly by sweeping horizontal gaps in increasing order until the gap exceeds the running minimum.

$$S_{\mathrm{factor}} = \min_{a \ne b} \sqrt{(a-b)^2 + \left(\pi^{-1}(a) - \pi^{-1}(b)\right)^2} \tag{9}$$

*Autocorrelation Peak-to-Sidelobe Ratio (APSR).* Introduced in [10] as the spatial aperiodicity of the permutation autocorrelation: the gathered sequence is standardized to zero mean and unit variance, and $r(k)$ is its aperiodic autocorrelation with $r(0) = 1$:

$$\mathrm{APSR} = -10 \log_{10} \max_{k \ne 0} |r(k)| \tag{10}$$

A high APSR means no nonzero lag reproduces the arrangement. It is the only logarithmic metric of the suite. [53] reports the same statistic, the peak sidelobe level of sequence design, as $20 \log_{10}$ (negative, smaller is better), and APSR negates and halves it by convention, which $|\rho|$ does not see.

*Laplacian Energy (LE).* A graph measure of permutation complexity [29]. The graph is built on symbol values with undirected edges $\{\pi(i), \pi(i+1)\}$, so it has $N - 1$ edges and no wrap-around edge; with $L = D - A$ its Laplacian, the suite reports the normalized squared Frobenius norm (11). This differs from [29], the sum of the absolute deviations of the Laplacian eigenvalues from the average degree.

$$\mathrm{LE} = \frac{\|L\|_{\mathrm{F}}^{2}}{N^2} = \frac{\mathrm{tr}(L^2)}{N^2} \tag{11}$$

Lemma 2. LE so defined is independent of $\pi$: the edge set makes the graph a Hamiltonian path on the N symbol values for every $\pi$, so $\mathrm{tr}(L^2) = 6N - 8$ and $\mathrm{LE} = (6N - 8)/N^2$ (proof and numerical check in Section S7). No invariant of this graph can separate interleavers, so C2 does not apply to LE at any N, and the association Table III reports for it is with the frame length. An edge between i and $\pi(i)$ would vary with $\pi$ only through its cycle type, which a burst channel does not act on (Section VIII-E).

## *D. A PRIORI, CODE-AWARE METRICS*

*Source Separation Factor ($S_{\mathrm{sf}}$).* The only published metric for this cell [10]: source-domain diversity inside a window of n consecutive transmitted symbols, the span a burst of n symbols can cover.

$$S_{\mathrm{sf}} = \frac{1}{n} \min_{1 \le j \le K} \min_{a,b \in S_j, a \ne b} |a - b| \tag{12}$$

Window $j = 1 \ldots K$ occupies the transmitted positions $C_j = \{ i : \lceil i/n \rceil = j \}$ and carries the source symbols $S_j = \{ \pi(i) : i \in C_j \}$; $S_{\mathrm{sf}}$ is the smallest gap between two members of any $S_j$, normalized by n. These windows are not the codewords, which are blocks of n consecutive source symbols (Section VI-G). The n source indices of a window lie in $1 \ldots N$, so no minimum gap exceeds $\lfloor (N-1) / (n-1) \rfloor$, and

$$S_{\mathrm{sf},max} = \frac{N-1}{n(n-1)} \tag{13}$$

$S_{\mathrm{sf}} = 1/n$ is the floor, reached when two originally adjacent symbols share a window; $S_{\mathrm{sf}} \ge 1$ means no window carries two symbols closer than n apart in the source.

*Guaranteed Burst Separation ($B_{\mathrm{guar}}$).* The classical interleaving guarantee of [11], [12] is stated here for an arbitrary permutation and measured against the objective: the longest contiguous burst for which no codeword receives more than t of its symbols, by construction rather than on average. With K codewords of n symbols and $p_{k,j}$ the transmitted position, given by $\pi^{-1}$, of the j-th symbol of codeword k, in increasing order and $1 \le j \le n - t$:

$$B_{\mathrm{guar}} = \min_{k,j} \left( p_{k,j+t} - p_{k,j} \right) \tag{14}$$

This is the closest that $t + 1$ symbols of one codeword come in the transmitted frame, minimized over codewords, so a burst of at most $B_{\mathrm{guar}}$ symbols leaves every codeword within capacity. It returns the classical guarantee where that is known: for the code-matched block interleaver [11], [12] and blockCM, it is exactly $t \cdot K$. It is (n,t)-aware, and it is a guarantee rather than an expectation, unlike the load statistics of Section VI-G.

## *E. A POSTERIORI, n-AWARE METRICS*

Computed from a realized error pattern and the codeword partition, they describe how a burst is distributed over the K codewords.

*Error Spreading Efficiency ($\eta_{\mathrm{ES}}$).* The ratio of infected codewords to the maximum number that could be infected, with $e_{\mathrm{tot}} = \Sigma i \; e_i$ the realized number of symbol errors in the frame:

$$\eta_{\mathrm{ES}} = \frac{K_{\mathrm{err}}}{\min(K, e_{tot})} \tag{15}$$

*Burst Spreading Diversity ($\Delta_{\mathrm{BS}}$).* The uniformity of the load across the infected codewords (inverse coefficient of variation):

$$\Delta_{\mathrm{BS}} = \frac{1}{1 + \mathrm{CV}_{\mathrm{inf}}},$$

$$\mathrm{CV}_{\mathrm{inf}} = \frac{\sigma(\{e_k : e_k > 0\})}{\mu(\{e_k : e_k > 0\})} \tag{16}$$

*Gini Improvement ($\Delta_{\mathrm{G}}$).* The reduction in the Gini coefficient of the error vector $\{e_1 \ldots e_K\}$ relative to no interleaving ($G_{\text{no-int}}$), with $G(e) = \Sigma_j \Sigma_k |e_j - e_k| / (2K \Sigma_k e_k)$ over all K codewords, those without errors included:

$$\Delta_G = G_{\text{no-int}} - G \tag{17}$$

The implementation clamps the difference to [0, 1]; on the reported field, the clamp is inactive ($\Delta_{\mathrm{G}} = 0$ in one of 792,400 in-scope trials, maximum 0.799).

## *F. A POSTERIORI, (n, t)-AWARE METRICS*

These also use the correction capacity t and are the only known metrics that express failure as well as dispersion [10].

*ECC Sustainability Score ($S_{\mathrm{ECC}}$).* The minimum remaining correction capacity over all codewords, a deterministic safety margin:

$$S_{\mathrm{ECC}} = t - \max_{k} e_k \tag{18}$$

$S_{\mathrm{ECC}} > 0$ leaves a margin in every codeword; at $S_{\mathrm{ECC}} = 0$ the worst codeword carries t errors and is still decodable, so a design search that treats 0 as failure rejects the boundary of the feasible region; $S_{\mathrm{ECC}} < 0$ means at least one codeword exceeds t errors.

*ECC Utilization ($U_{ECC}$).* The average decoder workload relative to capacity:

$$U_{\mathrm{ECC}} = \frac{1}{tK} \sum_{k} e_k \tag{19}$$

*ECC Violation Rate* ($V_{ECC}$). The fraction of codewords whose error count exceeds t (the released code records the count $K \cdot V_{ECC}$; within a length, the two differ only for the five extending methods):

$$V_{ECC} = \frac{1}{K} \sum_k I(e_k > t) \tag{20}$$

$U_{ECC}$ and $V_{ECC}$ behave in a way easily misread as noise (Section VIII-F).

## *G. A PRIORI LOAD STATISTICS*

These seven metrics evaluate every burst start position analytically; overT and excessLoad, with $B_{guar}$, fill the vacant cell of Section V-E. Let $e_k(s)$ be the number of errors codeword k receives from a burst of length B starting at s, e(s) the load vector over the K codewords, and s range over the $N - B + 1$ positions at which the burst fits. Two statistics summarize the load by its extremes:

$$\text{maxErrCW} = \max_s \max_k e_k(s) \tag{21}$$

$$\text{overT} = \frac{\left|\{s : \max_k e_k(s) > t\}\right|}{N - B + 1} \tag{22}$$

maxErrCW is the adversarial worst case, the load that optimum [12] and cluster-error [42] interleavers bound by construction, here for an arbitrary permutation. overT is the fraction of burst positions that defeat the code, a deterministic analog of frame-failure probability under one contiguous burst of fixed length at a uniform start. Three more summarize the load over the start positions:

$$\text{meanMaxCW} = \mathrm{E}_s\left[\max_k e_k(s)\right] \tag{23}$$

$$\text{cvLoad} = \mathrm{E}_s\left[\frac{\sigma(e_k(s) / e_k > 0)}{\mu(e_k(s) / e_k > 0)}\right] \tag{24}$$

$$\text{giniLoad} = \mathrm{E}_s[G(e(s))] \tag{25}$$

G is the Gini coefficient of Section VI-E applied to e(s): bounded, invariant to relabeling the codewords, counting those a burst leaves untouched, and directly comparable with $\Delta_G$. An even error count across codewords is the stated aim of a codeword striping for DNA storage named after the Gini index [54], and a channel-dependent counterpart selects DVB-T2 channel interleavers by the variance of the mean mutual information across FEC blocks [55]. meanMaxCW, cvLoad, and giniLoad are the design-time counterparts of $S_{ECC}$, $\Delta_{BS}$, and $\Delta_G$. None uses t, which enters through overT, excessLoad, and $B_{guar}$. All seven depend on $\pi$, the codeword partition, and the declared burst length (for excessLoad the set $\mathscr{B}$); no realization is sampled, so C1 and C3a hold, and C3b is vacuous.

*Expected Error Load (esLoad)*. The design-time counterpart of $\eta_{ES}$, averaged over the $N - B + 1$ start positions instead of over channel realizations:

$$\text{esLoad} = \frac{E_s[K_{\text{err}}(s)]}{\min(K, B)} \tag{26}$$

$K_{err}(s)$ counts the codewords touched by a burst of B beginning at s. The release recorded in advance the risk that esLoad would saturate near 1 and discriminate poorly; it attains 0.881 in all eight conditions (Table III) and rises on the grid that did not choose its B (Section VIII-C). Its association is positive where that of giniLoad is negative, as it should be: concentration goes with failure, the number of codewords reached with recovery. Table III reports absolute values, which hide the opposition.

*Excess Load (excessLoad).* overT records whether a burst drives some codeword past t, not by how much; excessLoad keeps the amount, the share of the errors of a burst landing beyond the capacity of the codeword it reaches, averaged over the burst lengths $\mathscr{B} = n \cdot \{1, 2, 4, 8, 12, 16, 24\}$:

$$\text{excessLoad} = \frac{1}{|B|} \sum_{B \in B} \frac{1}{B} \mathrm{E}_s\left[\sum_k max(0, e_k(s) - t)\right] \tag{27}$$

It is zero exactly when no start position defeats the code at any length of $\mathscr{B}$, where overT is zero too, and grows with the errors the decoder cannot correct. The mean over $\mathscr{B}$ replaces the choice of one burst length, at which the statistic is weaker and less stable (Section VIII-C). A count of the codewords a burst pushes past t, the design-time form of $V_{ECC}$, was scored beside it and is unstable across lengths (Table S4).

Each statistic evaluates one contiguous burst of B symbols at a time and samples no channel. B is fixed across the four regimes, whose realized bursts span two orders of magnitude, since a per-regime B would not be design-time; Section VIII reports the sensitivity to B.

*Evaluation cost.* One slide of the window changes two load entries, so the counts (codewords touched, over capacity, the maximum) are kept in O(1) per position by a load histogram and the sweep is O(N); giniLoad reads the Gini off that histogram in O(n) per position, so its sweep is O(Nn); excessLoad keeps the summed excess in O(1), with one sweep per length of $\mathscr{B}$. C6 holds for all seven.

## *H. METRICS REPORTED BUT NOT RETAINED*

The validation withdraws two of the metrics above and discards fourteen; Table III gives every verdict with its basis, and Section VIII-G the retained suite. Eight further structural quantities are scored and not retained, and Section S7 defines them: dispersion $\gamma$ [28], the spread $S_{new}$ [27], the attained S-random separation $S_{ach}$ [27], [56], $adj_\gamma$, which the released suite computes as its dispersion factor, and four quantities found in a search for counterparts of the suite: the span multiplicity $\Lambda_S$ [1], [55], [56], the mean span $S_{avg}$ [27], [55], and $\alpha_{He}$ and $\beta_{He}$ [57]. All are a priori and code-agnostic, and none reaches the declared association threshold. What is measured is association with block-code recovery, not adequacy for the objectives they were introduced for. Short-cycle counts and the connection index of [26] describe the Tanner graph of an iterative decoder and have no counterpart under bounded-distance decoding.

## VII. EVALUATION DESIGN

The design removes three further obstacles to comparison: length grids chosen to suit one method, a single burst model presented as general, and unpaired comparisons that forgo the largest available variance reduction.

### *A. A COMMON LENGTH GRID*

Interleaver methods carry incompatible length constraints: ARP requires $N \equiv 0 \pmod 4$ and, at $C = 4$, effectively $N \equiv 0 \pmod{60}$ within our lengths; DRP requires both dither periods to divide the length; prime-based constructions require primality or coprimality; matrix methods degenerate at prime lengths. The grid is therefore built by intersection, so no method is silently excluded or run outside its domain. The common grid holds the lengths at which every method except ARP is defined, $36m$ message symbols encoded to $N = 60m$ ($m = 1, \ldots, 50$; 60 to 3000), with no padding for any method that needs none; ARP runs on the standards grid, the eight lengths IEEE 802.16 tabulates (Section III-C), which also checks that conclusions are not an artifact of the common grid. One function produces the lengths and drives the precomputed permutation tables.

*Code and decoder.* A frame of $N = 60m$ symbols carries $36m$ message symbols drawn uniformly from an alphabet of ten values, encoded by a systematic RS (15, 9) code over the Galois field $GF(2^4)$ with primitive polynomial $x^4 + x + 1$ ($n = 15$, $t = 3$, $\tau = t/n = 0.2$). Decoding is hard-decision and bounded-distance; a codeword with more than $t$ errors is declared a failure, passing its message symbols uncorrected or miscorrected, and both enter DER. A corrupted symbol is replaced by a different value drawn uniformly from the message alphabet. A trial in which the uninterleaved baseline decodes without error is redrawn, since CR is undefined there, so every CR is conditional on a failing baseline. Coverage of the grid is reported beside construction cost (Section IX).

### *B. BURST REGIMES*

Four burst regimes are run for every method at every length, and correlations are computed within a regime before combining (Section VIII-A). 1) single: one contiguous burst of $\text{round}(\nu N)$ symbols at a uniform start, the classical worst case for a matrix interleaver. 2) multi: two or three non-overlapping bursts (count drawn uniformly) of total length $\text{round}(\nu N)$, each at least two symbols, with a random split. 3) and 4) Gilbert–Elliott [39], [40] with bad-state error probability $e_B = 1.00$ and 0.70: a two-state Markov chain started in its stationary distribution, with $P(\text{bad} \to \text{good}) = r = 1/\bar{B}$, $\bar{B} = \nu N/(3e_B)$, and $P(\text{good} \to \text{bad}) = p = qr/(1 - q)$, $q = \nu/e_B$, so the stationary error rate is $\nu$ and a frame holds about three bad-state episodes of geometric length, in agreement with the closed-form relations of [41]. At $e_B = 0.70$, an episode is corrupted only in part and carries several shorter error runs.

Each regime runs at five target densities $\nu$ from $0.9\tau$ to $1.34\tau$ (0.180 to 0.268), which places the mean load per codeword, $n\nu = 2.70$ to 4.02, on both sides of $t$. A Gilbert–Elliott mask is redrawn up to 50 times until its error count lies within half a bin ($\pm 0.011$) of the target; otherwise the closest draw is brought into the band by adding or removing errors at the edges of runs, which applies to 3.9% of masks at $e_B = 1.00$ and 2.2% at 0.70 and moves 1.7% and 1.3% of their errors on average (Section S6).

Eight sweeps were run, with the four regimes on each grid. The common grid holds 50 lengths with 25 methods (23 in the scope of Section III-D), the standards grid its 8 lengths with 26 methods (24 in scope). All methods were run and released (Section VII); the validation and the RES standardization use the in-scope set. Each sweep visits every length at the five densities with 35 Monte Carlo runs per cell, giving 175 trials per (method, length) cell, 8750 trials per method on the common grid, 1400 on the standards grid, and 1.02 million trial records; no normality is assumed, and uncertainty is carried by a block bootstrap over lengths (Section VIII-A).

Realized error structure differs across regimes by two orders of magnitude: on the common grid, Gilbert–Elliott at $e_B = 1.00$ gives a mean of 3.5 contiguous error runs per frame averaging 114 symbols (longest 809), and at $e_B = 0.70$ the same three episodes appear as 105 runs averaging 3.3 symbols (longest 39). These statistics come from masks redrawn with the campaign generator and settings, since per-trial burst records are not stored. In every bin of all eight sweeps, the mean realized density lies within 0.5% of its target, and $\kappa$ ranges from 0.995 to 1.003.

Every method in a trial receives the same burst mask, generated at the encoded length and zero-extended, so the corrupted positions are identical across methods (health checks, Section S4); only the density differs, and $C_{NN}$ charges it (Lemma 1).

### *C. PAIRED STATISTICAL DESIGN*

Every method sees the identical noise mask at every length, run, and noise bin, and methods are compared within these blocks, since the noise realization is the largest variance component and unpaired comparisons need far more trials for the same power. The substituted symbol values are drawn per method and reach the outcome only where a codeword exceeds $t$ and the decoder miscorrects. Given the shared mask, they do not depend on the method, so by linearity of expectation, the expected paired difference is the difference of the expected outcomes, whatever the decoder does when it miscorrects. Independent draws keep the paired difference unbiased but change its variance, which can rise or fall; the paired tests take uncertainty from the observed differences. Sharing the values too would remove the zero-mean component they add to each paired difference (Table S5).

The validation uses the pairing through the cell means, taken over the same masks for every method. To compare two methods, the suite reports a paired difference in RES with Holm–Bonferroni correction, an exact sign test over conditions, and Cohen’s $d_z$; the sign test is weaker than the Wilcoxon signed-ranks test [58] but free of its assumption that differences are commensurable across conditions.

Within-cell RES variance differs across methods by factors of 13 to 103, so none of the three assumes a common variance. The sign test has a floor fixed by the design, $2 \cdot 2^{-k}$ for k conditions (0.0078 at $k = 8$), which a Holm correction multiplies by the family size, so a primary family of at most six comparisons is named before the data are read (Section X).

### *D. VERIFICATION PROTOCOL*

The permutation-level checks of Section IV confirm that every interleaver is a bijection and that the parameters reported are those used. Campaign-level checks (completeness, sample size, balance, pairing, dependence, non-finite values, outliers, bootstrap stability, and per-test diagnostics) return the verdict, with no pass-rate score. Seven are blocking (H0 to H6: condition inventory, cell occupancy, pairing integrity, length resolution, field integrity, composite reconstruction, method field); each states what it cannot detect and is shown able to fail by a self-test that corrupts the data (Section S4).

The suite is released as code (implementations, derivation rules, grid generator, permutation tables, metric implementations, and analysis scripts) that regenerates every reported permutation and metric value; the campaigns were run under MATLAB R2025b with the Communications, Statistics and Machine Learning, and Signal Processing Toolboxes.

## VIII. METRIC VALIDATION

### *A. PROTOCOL*

Every metric is measured against the criteria of Section V-E by Spearman rank correlation with RES, since several metrics are bounded and none is assumed linear in RES. The correlation is computed within every condition so that no metric borrows standing from another channel and within each length, as C2 requires.

*Unit of analysis.* The unit is the (method, length) cell: C2 asks whether a metric orders methods at a fixed N, and the quantity ordered is the expected RES of a method there, the cell mean. Raw trial records answer C3b. Table III reports the cell-level statistic and Table S3 the per-trial one; the two are not ranked against each other, since a table mixing them favors the deterministic metrics.

Per-length correlations are combined by Fisher’s z, each weighted by $n - 3$ for n cells at that length. Confidence intervals are a block bootstrap over whole lengths, the level at which observations are dependent, with 5000 draws and one index set shared across metrics so that ratios keep their dependence; the common grid resamples fifty length blocks and the standards grid eight, so its percentile intervals are coarse.

*Data checks.* Every field of every condition was checked for equal length before any correlation, since skipping a non-finite value would leave one field shorter and offset; all eight conditions passed. A burst cannot exceed the frame, so every B is scored on the common support $N > \max B$, and the sample cannot drive the trend. Blocking was verified against the encoded-length column.

*Threshold and target.* $\theta = 0.30$ applies to every metric. RES is the reference because it alone charges a method for buying reliability with a rate; it is the objective of the benchmark, not a ground truth, so Table III also reports each association against CR alone and against the decoded error rate with no floor, correction, or standardization. $\theta$ lies clear of chance: a metric given one random value per (method, length) and scored identically over 5000 draws has a mean $|\rho|$ of 0.109 at its 95th percentile and 0.176 at its 99.9th, and never satisfies C2.

Six of the fourteen discarded metrics lie between 0.176 and $\theta$, so their association is weak, not absent; $\theta$ is an operational floor, not a claim of strength. Table III has no metric between 0.318 and 0.455, and moving $\theta$ from 0.25 to 0.40 changes one verdict (Table S4). Kendall’s $\tau$ at the matching threshold ($\tau = 0.20$) gives the same C2 verdict for all thirty metrics (rank agreement 0.995).

### *B. THE UNIT OF ANALYSIS CHANGES TWO VERDICTS*

Two metrics respond oppositely to the unit of analysis. Pooled per trial, $\text{sep}_{\min}$ scores 0.246 (one of eight conditions), and per cell within length 0.455 (all eight); $V_{ECC}$ moves from 0.371 (seven pooled conditions) to 0.297 (four per cell) because pooling counts the noise-level trend it shares with RES as discrimination; LE rises from 0.129 to 0.584 without reporting the permutation. The cause is dilution: RES varies with method, length, noise level, and realization; permutation metrics only with method and length. For $\text{sep}_{\min}$, conditioning on length gives 0.292, and averaging the trials of a cell gives 0.455, so realization scatter did most of the suppression; the correlation of length means is 0.177 against a median within-length correlation of 0.444, with the same sign.

Two metrics report the frame and not the permutation, and no correlation exposes either: $U_{ECC}$ is invariant to $\pi$ by construction (Section VIII-F), and LE by Lemma 2, its rank correlation with N being $-1.000$. A metric must therefore be shown to take more than one value across methods at fixed N, code, and burst model before its association is measured (Section X); the argument set cannot show this, since a metric can take $\pi$ as an argument and not depend on it. Table III keeps both rows so the signature can be recognized.

TABLE III
EVERY METRIC BY VERDICT: ASSOCIATION, CRITERIA, AND BASIS

| Metric | class | $\lvert\rho\rvert$ | pass | IQR | CR / DER | C2 | C4 | C5 | verdict | basis |
|---|---|---|---|---|---|---|---|---|---|---|
| $\Delta_G$ | a post., n | 0.924 | 8/8 | 0.042 | 0.908 / 0.886 | y | y | y | Rec | |
| $\eta_{ES}$ | a post., n | 0.924 | 8/8 | 0.043 | 0.919 / 0.924 | y | y | y | Rec | weaker per trial than $\Delta_G$ |
| giniLoad (B = 12n)* | a priori, n | 0.898 | 8/8 | 0.066 | 0.893 / 0.879 | y | y | y | Rec | |
| esLoad (B = 12n)* | a priori, n | 0.881 | 8/8 | 0.132 | 0.901 / 0.914 | y | y | y | Rec | the design-time counterpart of $\eta_{ES}$ |
| excessLoad (mean over $\mathscr{B}$)* | a priori, (n,t) | 0.872 | 8/8 | 0.059 | 0.871 / 0.868 | y | y | y | Rec | graded counterpart of overT |
| meanMaxCW (B = 24n)* | a priori, n | 0.862 | 8/8 | 0.060 | 0.853 / 0.826 | y | y | y | Rec | |
| $S_{ECC}$ | a post., (n,t) | 0.841 | 8/8 | 0.073 | 0.831 / 0.796 | y | y | y | Rec | the capacity margin $\Delta_G$ cannot express |
| $\Delta_{BS}$ | a post., n | 0.817 | 8/8 | 0.098 | 0.799 / 0.741 | y | y | y | Rec | read on cell means only |
| maxErrCW (B = 24n)* | a priori, n | 0.720 | 8/8 | 0.110 | 0.716 / 0.696 | y | y | y | Rec | a bound, not an average |
| $\eta_{sep}$ | a priori, agn. | 0.676 | 8/8 | 0.092 | 0.662 / 0.673 | y | y | y | Rec | cheapest proxy |
| $B_{guar}$ | a priori, (n,t) | 0.521 | 8/8 | 0.092 | 0.492 / 0.466 | y | y | y | Rec | a guarantee, not a rate |
| $sep_{min}$ | a priori, agn. | 0.455 | 8/8 | 0.112 | 0.386 / 0.381 | y | y | y | Rec | bounds the $\eta_{sep}$ mean below |
| cvLoad (B = 24n)* | a priori, n | 0.761 | 8/8 | 0.299 | 0.737 / 0.676 | y | y | n | NR | non-monotone in B |
| overT (B = 12n)* | a priori, (n,t) | 0.751 | 8/8 | 0.168 | 0.731 / 0.683 | y | y | n | Ret | retained with its spread |
| LE | a priori, agn. | 0.584 | 8/8 | 0.103 | 0.248† / 0.207† | n/a | y | y | WD | constant in $\pi$ by Lemma 2 |
| $U_{ECC}$ | a post., (n,t) | 0.583 | 8/8 | 0.098 | 0.250† / 0.209† | n/a | y | y | WD | reports the frame extension |
| APSR | a priori, agn. | 0.318 | 5/8 | 0.112 | 0.259† / 0.262† | n | y | y | Disc | rests on single methods |
| $V_{ECC}$ | a post., (n,t) | 0.297 | 4/8 | 0.457 | 0.312† / 0.318† | n | n | n | Disc | also fails C3b, C4, and C5 |
| $S_{sf}$ | a priori, n | 0.260 | 2/8 | 0.171 | 0.275† / 0.280† | n | y | n | Disc | feasibility threshold only |
| $S_{new}$ | a priori, agn. | 0.218 | 1/8 | 0.139 | 0.229† / 0.226† | n | y | y | Disc | stable across lengths and regimes |
| $adj_{min}$ | a priori, agn. | 0.189 | 0/8 | 0.215 | 0.081† / 0.084† | n | y | n | Disc | |
| $adj_{\gamma}$* | a priori, agn. | 0.187 | 0/8 | 0.135 | 0.124† / 0.145† | n | y | y | Disc | stable across lengths and regimes |
| $adj_{CV}$* | a priori, agn. | 0.179 | 0/8 | 0.124 | 0.169† / 0.174† | n | y | y | Disc | stable across lengths and regimes |
| $\Lambda_S$ | a priori, agn. | 0.175 | 0/8 | 0.131 | 0.183† / 0.165† | n | y | y | Disc | stable across lengths and regimes |
| $S_{factor}$ | a priori, agn. | 0.155 | 0/8 | 0.145 | 0.172† / 0.166† | n | y | y | Disc | |
| $S_{ach}$ | a priori, agn. | 0.097 | 0/8 | 0.127 | 0.114† / 0.102† | n | mix | y | Disc | sign not constant |
| $S_{avg}$ | a priori, agn. | 0.095 | 0/8 | 0.291 | 0.129† / 0.133† | n | mix | n | Disc | sign not constant |
| $\alpha_{He}$ | a priori, agn. | 0.059 | 0/8 | 0.156 | 0.089† / 0.105† | n | mix | n | Disc | sign not constant |
| $\gamma$ | a priori, agn. | 0.053 | 0/8 | 0.131 | 0.047† / 0.040† | n | mix | y | Disc | sign not constant |
| $\beta_{He}$ | a priori, agn. | 0.028 | 0/8 | 0.138 | 0.071† / 0.106† | n | mix | y | Disc | sign not constant |

$|\rho|$: Spearman correlation with RES on within-length (method, length) cell means, Fisher-z combined over lengths and averaged over 8 conditions; pass: conditions clearing $\theta = 0.30$ (C2: $\geq 6/8$); C4: sign kept in all 8; IQR: of the per-length correlations (C5: $\leq 0.15$). The per-trial association and the ratio D of C3b, related to but not equal to the intraclass correlation [59], are in Table S3, the full form of this table. C1 holds for every a priori metric, and for no a posteriori one (a no marks the stage at which a metric is read), C3a holds for every a priori metric, and all entries satisfy C6. C2 is not applicable (n/a) to LE and $U_{ECC}$, which vary within a length only through frame extension (Lemma 2; the numerator of $U_{ECC}$ is the error count of the trial); both withdrawn. Rec: recommended; Ret: retained with its across-length spread; NR: not recommended at any tested B; WD: withdrawn; Disc: discarded. Common support $N > 24n$, in-scope methods: 1012 cells over 44 common-grid and 120 over five standards-grid lengths. Design-time metrics are evaluated at the burst length in the metric column, excessLoad as its mean over $\mathscr{B}$ (Section VI-G). CR / DER: $|\rho|$ against CR alone and against the decoded error rate; †: fails C2 against that target; *: introduced here.

## *C. P3: A DESIGN-TIME METRIC NEAR PARITY*

P3, the strongest hypothesis of Section V-F, holds at the n-aware level. giniLoad reaches a within-length correlation of 0.898 over all eight conditions without sampling an error realization, against 0.924 for $\Delta_G$, which needs one and stands in the same n-aware column of Fig. 2; the ratio, resampled jointly, is 0.971 [0.907, 0.996]. Of the capacity-aware members, overT reaches 0.751 and fails C5, and excessLoad reaches 0.872 with a ratio of 0.943 [0.862, 0.976] to $\Delta_G$: the near-parity concerns the n-aware statistics, and the capacity level comes within about six per cent. Section VIII-H repeats the comparison in five further campaigns.

Whether the interval excludes 1 depends on the burst length (upper bound 0.996 and 0.993 at B = 12n and 16n, 1.002 and 1.007 at 8n and 24n). The supported claim is that a design-time metric attains $\approx 0.97$ of the association of $\Delta_G$ and of $\eta_{ES}$: the residual gap is at the resolution limit of the design, and the comparison favors $\Delta_G$, which shares the noise of the realization that produces the outcome. $\Delta_G$ measures the evenness of the errors one realized burst produced; giniLoad that of the load over every position the burst could have occupied, a harder question that explains the direction of the gap; at design time, $\Delta_G$ does not exist.

$\eta_{ES}$ and $\Delta_G$ are indistinguishable on C2 (ratio interval [0.947, 1.042]) and separable on C3b, where $\Delta_G$ is the stronger per realization (Table III); $\Delta_G$ is therefore the primary metric of that cell, and $\eta_{ES}$ corroborates it.

*The burst length matters and saturates.* giniLoad (Fig. 3) rises from 0.386 at B = n to 0.896 at 8n and flattens (0.898, 0.890, 0.890 at 12n, 16n, 24n); the recommendation $B \approx 8n$ to 12n rests on that knee, which, restricting to the admitted methods, leaves at 8n while raising the contrast across it from 1.8 to 2.3. overT peaks at 0.751 at 12n and falls to 0.611 by 24n, where almost every start fails, and the threshold saturates. excessLoad has no plateau: it peaks at 0.827 at 12n, falls to 0.779 by 24n, and its spread across lengths reaches 0.425 at 8n, while its mean over the seven lengths reaches 0.872 with a spread of 0.059, which is why Table III reads it that way. Read as a mean over $\mathscr{B}$, giniLoad reaches 0.911 but does not stay above its 12n value in the further campaigns (Table S4), so its reading is unchanged.

The selected B was checked on the standards grid, which took no part in choosing it: B was the argmax on the common grid and read off on the standards grid. Five of six score higher there (giniLoad 0.893 to 0.903, esLoad 0.874 to 0.889, meanMaxCW 0.852 to 0.871, maxErrCW 0.707 to 0.733, cvLoad 0.723 to 0.799). Only overT falls (0.765 to 0.738), and excessLoad reads 0.872 on both. The standards grid holds 8 lengths, 5 on the common support, a subset of the common grid with a different in-scope field and independent trials, so this is an internal cross-grid check against overfitting, not an independent replication.

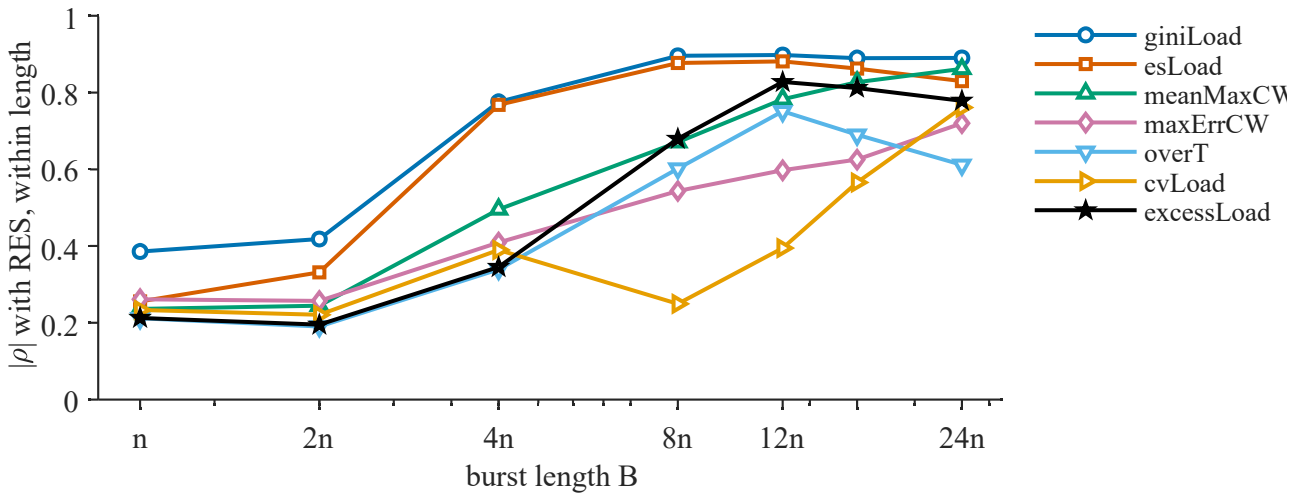

FIGURE 3. Within-length rank association with RES against the burst length B of each design-time statistic (log axis). Table III reads each at its maximizing B on the common grid and excessLoad as its mean over the seven lengths.

## *D. P2: DISTRIBUTIONAL MOSTLY BEATS EXTREMAL*

P2 holds at the ends and fails in the middle among the design-time metrics: the distributional giniLoad leads, and the extremal maxErrCW is last, but meanMaxCW, extremal in the codeword index, outranks the distributional cvLoad by 0.10. Among the a posteriori metrics, it holds only for the leader $\Delta_G$; $S_{ECC}$ leads $\Delta_{BS}$ by 0.02, a gap the design does not resolve.

The exception weakens under the alternative admissibility rule: with the two inadmissible methods, cvLoad falls most of any metric and ranks last among the design-time statistics, as P2 states (Table S4). P2 is therefore supported in part in the admissible field.

*The sharper, within-form half of P2 survives. Both giniLoad and cvLoad are distributional, but cvLoad measures only the codewords carrying errors, whereas giniLoad includes all K; excluding the untouched codewords, whose number the permutation determines, costs 0.14 of association (0.761 against 0.898). cvLoad is also the only metric non-monotone in its parameter (0.761 at B = 24n, 0.390 at 4n, 0.250 at 8n), clearing $\theta$ in eight conditions at one length and two at another; with the widest IQR among the metrics passing C2, it fails C5 and is recommended at no tested B.*

## *E. P1: CLASS BOUNDS, MECHANISM DECIDES*

$\eta_{sep}$, a priori and code-agnostic, reaches 0.676, below the seven load statistics of Section VI-G and ahead of every channel-dependent metric except the four strongest. As P1 states, information consumed bounds but does not determine association: $\eta_{sep}$ uses the same information as every code-agnostic metric, but its mean separation of originally adjacent symbols captures how far the positions of a contiguous burst spread. $sep_{min}$, the minimum of the same separations, reaches 0.455, while the code-aware $S_{sf}$ fails C2 (two of eight conditions). Of the 15 code-agnostic metrics, 12 fail the criterion, 1 is constant in the permutation, and 2 are the two above; the three strongest metrics are all code-aware.

The a posteriori row of Fig. 2 has no code-agnostic member, so every a priori against a posteriori comparison is confounded with code awareness. The load statistics break the confound in one direction: a priori and code-aware, they score with the strongest a posteriori metrics, evidence that code awareness carries most of the difference. They are of our construction, so the evidence is limited. An independent comparison of memory interleavers under synthetic three-dimensional correlated faults computes the minimum and mean distance between bits of one codeword [60], both a priori and n-aware, the minimum being the counterpart of $B_{guar}$ at $t = 1$; it reports that neither predicts the frame error rate alone and that no fixed mapping is best under every fault geometry.

## *F. DISCARDS, STABILITY, AND ONE EXCLUSION*

*C4.* Every recommended metric keeps its sign in all eight conditions. VECC, which clears $\theta$ in 4 of 8, also fails C4: its sign reverses between regimes, 0.63 and 0.45 under the partially corrupted Gilbert–Elliott regime and −0.53 and −0.49 under multiple bursts, with the other four conditions near zero. Realized burst lengths in the two Gilbert–Elliott regimes (means 3.3 and 114 symbols, Section VII-B) vary enough between trials to blur the rank order, and D shows it: 0.78 as a median, below 1 in six conditions, and the only metric in the suite below 1 (Fig. 4).

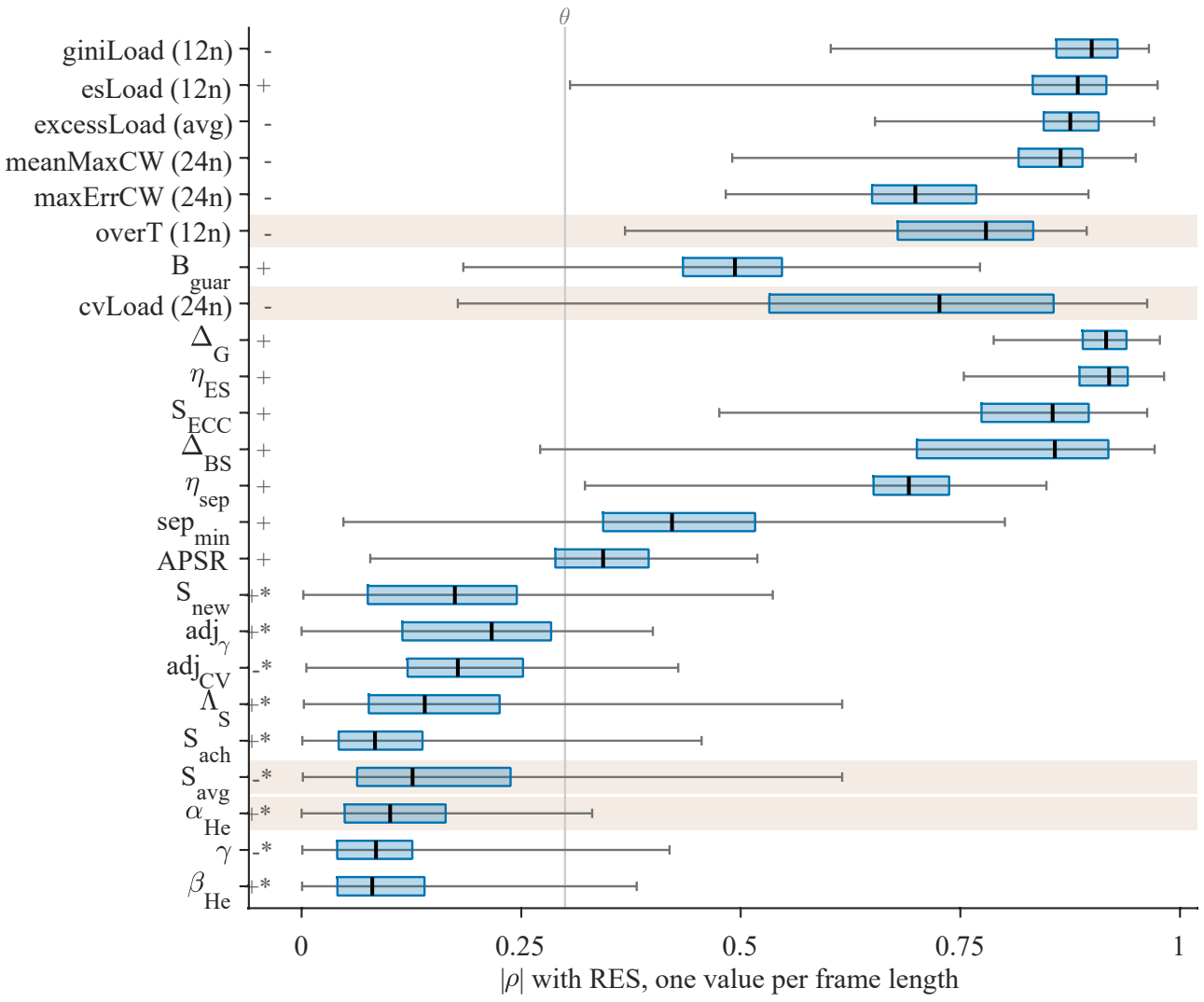

FIGURE 4. Per-length rank association over the common grid for retained metrics and all code-agnostic quantities failing C2, ordered by $|\rho|$. Boxes pool all eight conditions, so their width reflects between-condition differences and may exceed Table III's within-condition C5 statistic. Shading indicates C5 failure; a “*” marks a sign reversal. excessLoad is drawn as its mean over $\mathscr{B}$. LE and UECC, both withdrawn, are omitted.

C5. cvLoad and overT pass C2 and fail C5, and five more metrics fail both; for these seven, the average summarizes disagreement between lengths. $\Delta_{BS}$, which passes C5 on the admissible field but fails it on the full field (Table S4) and is the weakest a posteriori metric per trial, is recommended as corroborating and on cell means only.

*C3b, measured.* The channel-dependent metrics have a median D between 1.7 and 3.7 (Table S3), higher under a single burst, whose realizations differ only in position. Their between-method component exceeds their within-cell component, and their cost against the design-time metrics is the channel model they require.

*Discards.* The fourteen metrics that fail C2 (Table III, Fig. 4) should not be used to rank interleavers; their values are reported in full so the basis can be checked. Five of them also fail C5 ($V_{ECC}$, $S_{sf}$, $adj_{min}$, $S_{avg}$, $\alpha_{He}$); the other nine, APSR, $S_{factor}$, $adj_{CV}$, and six quantities of Section VI-H, are stable across lengths and fail on association alone.

$U_{ECC}$ is withdrawn although its $|\rho|$ clears $\theta$ in all eight conditions: by (19) it is the total error count of a trial over K and t, so across the methods that do not extend the frame its spread is zero in every trial, and its association with RES (0.56 to 0.60 within length) is the padding contrast RES already charges through BE; it falls against CR alone (Table S4).

VECC, whose numerator counts the codewords loaded beyond t and so depends on the permutation, is discarded on measurement: it fails C2, C4 and C5, with the widest IQR in the study. Conditioning on VECC leaves the Ssf–CR association in place in seven conditions of eight, and neither leg of the path is strong enough to carry it.

*Sensitivity.* Table S4 reads Table III under another admissible field, threshold, target, standardization set, method field, and operating point (Section S3.1). The three leading metrics move by at most 0.038, and few verdicts change: admitting the two out-of-scope methods lets APSR and $S_{sf}$ pass C2 and $\Delta_{BS}$ fail C5; $\theta = 0.25$ or a target without the floor lets APSR pass C2; a C5 threshold of 0.13 or 0.17 changes esLoad or overT (no verdict changes in [0.132, 0.168), a value equal to the threshold passing); against CR alone or the decoded error rate, LE and $U_{ECC}$ fall below $\theta$. Against the decoded error rate with no floor, correction or standardization, the leaders stand at 0.886, 0.924, and 0.879, and every recommended metric passes C2, so the validation does not rest on the declared composite.

The leaders hold with any single method or any one of five method families left out, and on the harder trials alone, those whose mean load per codeword exceeds t. The separation metrics do not hold without the block lineage; twelve of the twenty-three in-scope methods: $\eta_{sep}$ falls to 0.402 and $sep_{min}$ to 0.299, so a design outside that family should not be ranked on them alone.

## *G. THE RETAINED SUITE*

Within a stage, the stage-usable metric of a cell with the highest within-length association is primary, and the others corroborate it. In the a priori (n,t)-aware cell, excessLoad is primary, the strongest member stable across lengths, and Bguar, also stable, is read beside it as a guarantee where excessLoad is an average. The retained suite, with its roles: after a campaign, $\Delta_G$ is primary, $S_{ECC}$ complementary, and $\eta_{ES}$ and $\Delta_{BS}$ (on cell means only) corroborate; at design time, giniLoad is primary with excessLoad as its capacity-aware complement, esLoad, meanMaxCW, maxErrCW, and $B_{guar}$ corroborate, and overT is retained with its spread; where the code is unknown, $\eta_{sep}$ is primary and $sep_{min}$ corroborates. Table S6 states what each measures and the metric it is read alongside. The retained metrics are not independent: within a length, the load statistics and the a posteriori metrics are closely associated (mean $|\rho|$ between pairs mostly 0.80 to 0.97; ΔG and giniLoad 0.97). In a rank-partial correlation with RES, within length and combined as in Section VIII-A, no design-time metric except esLoad (0.29, in 4 of 8) keeps an association clearing $\theta$ in more than one condition once giniLoad is held fixed, whereas ΔG and ηES keep 0.50 and 0.53 in all eight: the realized pattern carries information the permutation does not. With ΔG held fixed, giniLoad adds 0.08 and excessLoad 0.23 (3 of 8), the capacity margin the realized pattern lacks; given giniLoad, excessLoad keeps 0.09. At design time, the suite therefore measures the evenness of the load, and its other members are read for what the joint readings of Section S12 let them diagnose, not as additional predictors.

## *H. FURTHER CODES AND A LOWER DENSITY BAND*

The verdicts above belong to one configuration (Section V-G). Five further campaigns, each analyzed as in Section VIII-A, measure which of them move: RS (31, 21) over $GF(2^5)$, $t = 5$, and RS (24, 16), $t = 4$, shortened from RS (31, 23), change n; RS (15, 11), $t = 2$, and RS (15, 7), $t = 4$, keep $n = 15$ and every permutation of the primary campaign and change t; and RS (15, 9) is repeated with the density band moved to $[0.50, 0.90]\tau$, so the mean load per codeword (1.5 to 2.7) lies below t. Together they hold 3.95 million trial records and pass the blocking health checks; their grids, the error values they share across methods, and a check with duplicate permutations removed are given in Section S8.

*Associations hold in the capacity band.* The fourteen metrics that pass C2 in Table III and are not withdrawn pass it in every further campaign, except $sep_{min}$ at RS (31, 21), which rests on the block lineage ($B_{guar}$ passes at $t = 2$ in six of eight conditions). Twelve of the fourteen discarded metrics fail C2 everywhere in the band; $V_{ECC}$ ($t = 2$ and 4, its sign negative at $t = 2$ and changing between regimes at $t = 4$) and $S_{avg}$ (RS (31, 21), three of four conditions) clear it but fail C5 (Table IV). Every recommended metric keeps its sign in every condition of every campaign, and LE and $U_{ECC}$ again clear $\theta$ (0.57 to 0.66), as an association from the frame would.

*P3 holds in every campaign.* The ratio of giniLoad at $B = 12n$ to $\Delta_G$ is 0.970 at RS (31, 21), 0.958 at RS (24, 16), 0.984 at $t = 2$, and 0.973 at $t = 4$, against 0.971 in Table III; for excessLoad it is 0.963, 0.966, 0.975, and 0.967, against 0.943; every 95% interval contains 1. $\Delta_G$ or $\eta_{ES}$ leads the a posteriori metrics and giniLoad the design-time statistics in every campaign except RS (24, 16), where excessLoad leads (0.860 against 0.853).

At $n = 15$, the code axis separates: an n-aware design-time statistic reads $\pi$, $n$, and $B$ only, so its association moves by at most 0.07 between $t = 2$ and $t = 4$, while overT and $B_{guar}$, which read $t$, move most, and excessLoad stays between 0.872 and 0.906 (Table IV).

Stability depends more on $n$ than on $t$. At $n = 15$, the C5 verdicts of Table III recur at $t = 2$ and 4 except for $\Delta_{BS}$ at $t = 2$ (IQR 0.178); seven of the fourteen fail C5 at RS (31, 21) and two at RS (24, 16), while cvLoad passes at both. Fewer lengths do not explain this, and part of it follows from the number of codewords per frame, which $n$ sets at a given $N$ (Section S8). The preferred burst length moves as well: the maximum of giniLoad lies between $8n$ and $24n$, always within 0.021 of $12n$, and that of esLoad between $4n$ and $24n$; excessLoad, read over $\mathscr{B}$, needs no such choice.

TABLE IV
VERDICTS AT SIX CONFIGURATIONS: ASSOCIATION AND ACROSS-LENGTH SPREAD

| Metric | Verdict | RS (15, 9)<br>Table III | RS (15, 9)<br>$[0.50, 0.90]\tau$ | RS (15, 11)<br>$t = 2$ | RS (15, 7)<br>$t = 4$ | RS (31, 21)<br>$t = 5$ | RS (24, 16)<br>$t = 4$ |
| --- | --- | --- | --- | --- | --- | --- | --- |
| $\Delta_G$ | Rec | 0.924 / 0.042 | 0.959 / 0.030 | 0.903 / 0.048 | 0.936 / 0.037 | 0.850 / 0.076 | 0.890 / 0.055 |
| $\eta_{ES}$ | Rec | 0.924 / 0.043 | 0.947 / 0.034 | 0.882 / 0.066 | 0.905 / 0.048 | 0.861 / 0.039 | 0.884 / 0.047 |
| giniLoad ($B = 12n$) | Rec | 0.898 / 0.066 | 0.902 / 0.092 | 0.889 / 0.080 | 0.911 / 0.059 | 0.824 / 0.091 | 0.853 / 0.100 |
| esLoad ($B = 12n$) | Rec | 0.881 / 0.132 | 0.868 / 0.118 | 0.859 / 0.109 | 0.849 / 0.059 | 0.781 / 0.111 | 0.822 / **0.155** |
| excessLoad (mean over $\mathscr{B}$) | Rec | 0.872 / 0.059 | 0.886 / 0.075 | 0.880 / 0.082 | 0.906 / 0.063 | 0.819 / 0.081 | 0.860 / 0.093 |
| meanMaxCW ($B = 24n$) | Rec | 0.862 / 0.060 | 0.871 / 0.098 | 0.867 / 0.068 | 0.904 / 0.051 | 0.688 / **0.172** | 0.798 / 0.125 |
| $S_{ECC}$ | Rec | 0.841 / 0.073 | 0.848 / 0.075 | 0.793 / 0.109 | 0.895 / 0.054 | 0.664 / **0.176** | 0.766 / 0.125 |
| $\Delta_{BS}$ | Rec | 0.817 / 0.098 | 0.644 / **0.152** | 0.656 / **0.178** | 0.913 / 0.044 | 0.752 / 0.124 | 0.804 / 0.085 |
| maxErrCW ($B = 24n$) | Rec | 0.720 / 0.110 | 0.743 / 0.111 | 0.735 / 0.115 | 0.786 / 0.091 | 0.584 / **0.183** | 0.643 / 0.139 |
| $\eta_{sep}$ | Rec | 0.676 / 0.092 | 0.663 / 0.113 | 0.670 / 0.109 | 0.715 / 0.127 | 0.467 / **0.194** | 0.533 / **0.153** |
| $B_{guar}$ | Rec | 0.521 / 0.092 | 0.596 / 0.091 | 0.388 / 0.128 | 0.631 / 0.085 | 0.522 / **0.211** | 0.560 / 0.121 |
| $sep_{min}$ | Rec | 0.455 / 0.112 | 0.496 / 0.106 | 0.494 / 0.137 | 0.551 / 0.114 | $0.232^{\dagger}$ / **0.199** | 0.380 / 0.123 |
| cvLoad ($B = 24n$) | NR | 0.761 / **0.299** | 0.765 / **0.247** | 0.774 / **0.293** | 0.825 / **0.265** | 0.804 / 0.119 | 0.838 / 0.104 |
| overT ($B = 12n$) | Ret | 0.751 / **0.168** | 0.772 / **0.175** | 0.587 / **0.156** | 0.726 / **0.283** | 0.485 / **0.158** | 0.723 / 0.135 |
| LE | WD | 0.584 / 0.103 | 0.573 / 0.098 | 0.588 / 0.102 | 0.599 / 0.091 | 0.607 / 0.098 | 0.658 / 0.063 |
| $U_{ECC}$ | WD | 0.583 / 0.098 | 0.572 / 0.095 | 0.587 / 0.095 | 0.598 / 0.087 | 0.601 / 0.109 | 0.650 / 0.072 |
| $V_{ECC}$ | Disc | $0.297^{\dagger}$ / **0.457** | 0.866 / 0.061 | 0.416 / **0.304** | 0.489 / **0.337** | $0.387^{\dagger}$ / **0.205** | $0.262^{\dagger}$ / **0.385** |
| $S_{sf}$ | Disc | $0.260^{\dagger}$ / **0.171** | 0.334 / **0.202** | $0.245^{\dagger}$ / **0.188** | $0.271^{\dagger}$ / **0.167** | $0.186^{\dagger}$ / **0.207** | $0.178^{\dagger}$ / 0.119 |
| other twelve discarded | Disc | $\leq 0.318^{\dagger}$ / $\leq 5/8$ | $\leq 0.278^{\dagger}$ / $\leq 3/8$ | $\leq 0.235^{\dagger}$ / $\leq 0/8$ | $\leq 0.272^{\dagger}$ / $\leq 3/8$ | $\leq 0.361$ / $\leq 3/4$ | $\leq 0.243^{\dagger}$ / $\leq 0/4$ |

Each cell is $|\rho|$ / IQR, scored as in Table III, each design-time statistic at the burst length in the metric column, so the burst length is not chosen again. †: fails C2 ($\theta$ cleared in fewer than 6 of 8, or 3 of 4, conditions); a bold IQR fails C5. The first four columns have eight conditions over the common and standards grids (44 and 5 lengths on the common support $N > 24n$), RS (31, 21) and RS (24, 16) four (17 and 23 lengths); every column but the second uses the band $[0.90, 1.34]\tau$, $\tau = t/n$. The verdict is that of the primary configuration. The last row gives the largest $|\rho|$ and the largest pass count among APSR, $S_{new}$, $adj_{min}$, $adj_{\gamma}$, $adj_{CV}$, $S_{factor}$, $S_{ach}$, $\gamma$, $\Lambda S$, $S_{avg}$, $\alpha_{He}$, and $\beta_{He}$, taken separately; only $S_{avg}$ clears C2 at RS (31, 21) and fails C5 there (0.161).

Below capacity, the burst scale changes two verdicts (Table IV): $\Delta_{BS}$ fails C5, and $V_{ECC}$, discarded in the capacity band, satisfies C2, C4, and C5, negative in all eight conditions, since a count of capacity violations orders methods while violations are rare and loses that power once most codewords exceed $t$. The ratios of giniLoad and excessLoad to $\Delta_G$ drop to 0.941 [0.837, 0.981] and 0.924 [0.815, 0.986], the widest gaps of the six configurations, and $S_{sf}$ clears C2 (seven of eight) but fails C5 (0.202). The burst scale (Table S5) is therefore an attribute that changes verdicts, and the discard of $V_{ECC}$ is a property of the band, not of the metric.

## IX. METHODOLOGICAL FINDINGS

The defects below occurred in the harness of this study and are not specific to interleavers; each is silent, returning confident but wrong output.

Parameter contamination is invisible in results: the ranking stays plausible, and the code is correct for the permutation it computes (Section III-A), so only a comparison with the primary source detects it.

*The unit of analysis decides which metrics are discarded*: $sep_{min}$ and $V_{ECC}$ change the verdict between pooled trial records and within-length cell means in opposite directions (Section VIII-B). A benchmark should state its unit, report the alternative beside it, and not rank the two together. An incomplete factorial produces an explanation that is internally consistent and wrong: two metrics whose correlations differ between burst models can, with conditions missing, appear to differ by length grid, and incompleteness leaves no internal sign, so the factorial is completed by design.

A channel is verified at the symbol, not at the mask: two defects in the further campaigns changed no count the health checks read and were found only from implausible values, and the harness now stops a trial in which a symbol changes outside the mask or the metric code differs from the simulated one. Timing inside a Monte Carlo sweep measures a table lookup, not construction; measured with the tables disabled, twenty of the 23 in-scope constructions scale with exponents of 0.69–1.45 from $N = 10^3$ to $10^5$, and the three that search for parameters are reported with both findings in Section S11.

*A floor in an outcome measure is not neutral*. blockCM decodes worse than no interleaving in 14.7% of its trials, against 2.1% for convCM and 1.0% for DRP, mostly where the mean load per codeword exceeds $t$, since an equal load then puts every codeword over $t$ at once. Without the floor, its mean CR is 0.465 instead of 0.513, while convCM and DRP move by at most 0.003, so a floored target weights methods unequally. The metrics do not see it (above capacity the $S_{ECC}$ and $\Delta_G$ of blockCM are as high as anywhere, its $V_{ECC}$ equal to that of its neighbors), but the share of floored trials does, and Section S12 carries it as a joint reading; removing the floor changes no retained verdict (Section VIII-F).

*Limitations.* The validation covers RS codes with $n \leq 31$ and hard-decision decoding; longer codes such as RS (255, 223)

need frames far beyond 3000 symbols for within-length ranking. The outcome counts residual message symbols; a word- or frame-error outcome may reverse the effect of even loading near capacity, and its verdicts are unestablished. Every CR is conditional on a failing baseline (Section VII-A), which binds more often as the density falls. Learning-based interleavers are excluded; their permutations can be scored once the model, training, and output are documented (Section III). Under errors-and-erasures or soft-decision decoding, with RS, low-density parity-check (LDPC), turbo, or polar codes, the error count no longer decides failure, and Section VIII must be re-established. The confound of Section VIII-E is resolved in one direction only. The two grids differ in length count and method set, so regime attribution rests on the burst-model split, which varies independently of the grid. Bursts do not wrap around the frame, so positions near its ends are hit less often, and an interleaver that sends the message part of every codeword in one stretch, as blockCM does, is charged more message errors than its loads imply.

RES is standardized within each condition over the in-scope methods, which makes the standardization set a measurement parameter (Section VIII-F). The floor affects both extremes: $CR = 0$ occurs in under 5% of trials for most methods but over 30% for the two out-of-scope frequency interleavers, compressing differences among the least-recovering methods and favoring concentrated losses among the best.

*Audit effort was not blind to outcome*: the highest-scoring methods were examined first, so a residual implementation error is more likely in a method that scored low. Wall-clock time in MATLAB on one machine supports the scaling exponents and makes no claim about hardware cost.

## X. PROTOCOL FOR APPLYING THE SUITE

To evaluate an interleaver this paper does not contain, take these steps in order.

1) Declare the impairment model and the attributes of Table S5 (S1 to S3 of Section III-D); below the capacity band, $V_{ECC}$ is reconsidered (Section VIII-H).

2) Screen each method by its permutation (A1, A2); a failure is out of scope, neither ranked nor dropped (Section III-D).

3) Record the provenance tier of every parameter; a BD result is not quoted for the published method (Section III-B).

4) Fix lengths, regimes, noise levels, replicates, and the standardization set together, and check the realized noise against its label (Sections VII-B, VIII-F).

5) Compute the attainable-p floor, $2 \cdot 2^{-k}$ for k conditions, and name the primary family in advance (Section VII-C).

6) Block on a shared mask, void a trial failing for one method for all, and verify pairing on a column identical across methods (Sections VII-C, S4).

7) Evaluate each design metric at the burst length of Table III, or over its plateau when B is unknown (Section VIII-C).

8) Correlate cell means within length, report the per-length spread, and first confirm that the metric varies across methods (Section VIII-B).

Each retained metric is read alongside the metric Table S6 names for it, the composite through its two terms in (4), and a value within a bracket computed at the same N and B between the identity permutation and uniformly random permutations (Fig. S2). Section S12 gives the full reading guide, with its scope, the composite split, and the joint readings of Table S7.

## XI. CONCLUSION

This paper supplies provenance rules for partly published interleaver parameters, and metrics measured against a decoded outcome, rather than a ranking; the 26 methods are test material. Of 30 metrics scored against six criteria, thirteen are carried forward, six of them introduced here (Table III). The class that scores a permutation against the correction capacity without sampling, empty among the reviewed metrics, is filled by overT, excessLoad, and $B_{guar}$, and a design-time metric comes within 0.026 of its channel-dependent counterpart and within 0.06 in every further campaign.

The verdicts belong to their configuration: in five further campaigns the association verdicts hold within the capacity band, length stability varies more with n than with t, and the count of capacity violations becomes strong below capacity. The unit of analysis and a floored outcome can each change the standing of a metric (Section IX). Extensions include soft-decision decoding, two-stage interleaving, where the screen and the metrics apply to the composed permutation, bit-oriented codes, and an exchange rate that would let construction cost enter the composite. A score standardized within a condition is not comparable across studies without a shared scale-free reference.

## DATA AVAILABILITY

The evaluation suite is available on GitHub (https://github.com/Sirmen/interleaver-benchmark-suite) and archived as release v1.2.0, commit c868d7c [61]; https://doi.org/10.5281/zenodo.23170142 resolves to the latest version. The campaign data, including the five campaigns of Section VIII-H, and the per-method results are archived as version 2.1.0 of the data record [62]; https://doi.org/10.5281/zenodo.23136340 resolves to its latest version. Every released parameter carries its provenance label. The Supplementary Material accompanies this article.

## ACKNOWLEDGMENT

During the preparation of this work, the author used Claude (Anthropic) throughout the article and its Supplementary Material to edit language and structure, including condensing and rewording the author’s drafts, and to check the consistency of numbers, tables, and cross-references. The research design, code, data, analyses, and conclusions are the author’s own. The author reviewed and edited all such content and takes full responsibility for the publication.

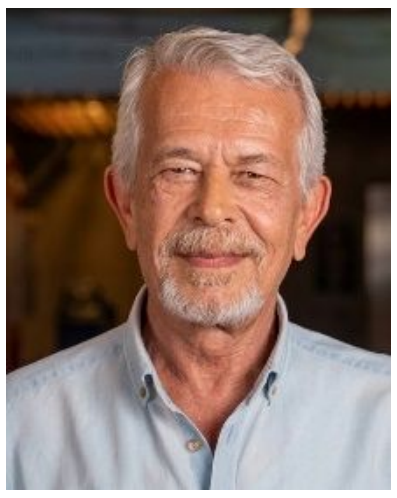

**REFIK TANJU SIRMEN** received the M.S. degree in information systems from the Naval Postgraduate School, Monterey, CA, USA, in 1986, and the Ph.D. degree in computer engineering from Istanbul Technical University, Istanbul, Türkiye, in 2022. He served as a naval officer and then held managerial positions, as project manager, regional manager, and general manager, at companies developing projects based mainly on automatic identification technologies. He is currently an Assistant Professor and the Head of the Department of Computer Technologies, Maritime Advanced Vocational School, Pîrî Reis University, Istanbul. His research interests include artificial intelligence, coding theory, information theory, barcodes, and fuzzy logic.

# SUPPLEMENTARY MATERIAL

# A Code-Aware Evaluation Framework for Interleavers Under Burst Errors: Metric Taxonomy, Validation, and Parameter Provenance

*Refik Tanju Sirmen, Piri Reis University, tsirmen@pirireis.edu.tr, ORCID 0000-0001-5014-4780*

Sections and tables are numbered S1 to S12, figures S1 and S2, and equations (S1) to (S4); every other section, table, figure, equation, and reference number refers to the article.

## *S1. Structural Screen of Every Method*

The full form of the structural screen of Section III-D: widest block, reach, and load under a burst of $8n$ for every method at $N = 1200$ and 1440.

TABLE S1: STRUCTURAL SCREEN FROM THE PERMUTATION ALONE, AT TWO FRAME LENGTHS

| Method | widest block | reach | positions over t | worst load | A1 |
| --- | --- | --- | --- | --- | --- |
| freqDeterm | 0.033 / 0.028 | 0.033 / 0.027 | 100 / 100 | 15 / 15 | FAILS A1 |
| freqRandom | 0.033 / 0.028 | 0.032 / 0.027 | 100 / 100 | 15 / 15 | FAILS A1 |
| diagonal | 0.998 / 0.999 | 0.604 / 0.535 | 100 / 100 | 15 / 15 | passes |
| spiral | 0.999 / 0.999 | 0.943 / 0.948 | 100 / 100 | 15 / 15 | passes |
| chaotic | 1.000 / 1.000 | 0.981 / 0.983 | 78.7 / 80.3 | 10 / 8 | passes |
| algebraic | 0.999 / 0.999 | 0.985 / 0.988 | 100 / 100 | 8 / 8 | passes |
| random | 1.000 / 1.000 | 0.973 / 0.980 | 99.7 / 96.8 | 7 / 8 | passes |
| time | 0.999 / 0.999 | 0.967 / 0.972 | 100 / 100 | 7 / 7 | passes |
| prime | 0.999 / 0.999 | 0.948 / 0.972 | 99.3 / 96.3 | 7 / 6 | passes |
| helicalScan | 0.999 / 0.999 | 0.971 / 0.973 | 100 / 100 | 6 / 6 | passes |
| srandom | 1.000 / 1.000 | 0.980 / 0.989 | 93.9 / 74.7 | 5 / 5 | passes |
| latinSquare | 0.999 / 0.999 | 0.963 / 0.960 | 69.4 / 63.1 | 5 / 5 | passes |
| goldenRP | 0.999 / 0.999 | 0.947 / 0.967 | 100 / 0.0 | 5 / 3 | passes |
| snake | 0.999 / 0.999 | 0.975 / 0.975 | 86.6 / 96.5 | 4 / 4 | passes |
| convolutional | 0.999 / 0.999 | 0.975 / 0.975 | 100 / 100 | 4 / 4 | passes |
| helical | 0.999 / 0.999 | 0.973 / 0.974 | 100 / 100 | 4 / 4 | passes |
| hierarchical | 0.999 / 0.999 | 0.959 / 0.965 | 100 / 100 | 4 / 4 | passes |
| matrix | 0.998 / 0.999 | 0.943 / 0.948 | 100 / 100 | 4 / 4 | passes |
| S | 1.000 / 0.999 | 0.972 / 0.962 | 0.0 / 0.0 | 3 / 2 | passes |
| drp | 0.999 / 0.999 | 0.958 / 0.958 | 0.0 / 0.0 | 3 / 2 | passes |
| turbo | 0.999 / 0.999 | 0.855 / 0.854 | 0.0 / 0.0 | 3 / 3 | passes |
| block | 0.998 / 0.999 | 0.943 / 0.948 | 0.0 / 0.0 | 3 / 3 | passes |
| multiDim | 0.998 / 0.999 | 0.907 / 0.909 | 0.0 / 0.0 | 2 / 2 | passes |
| blockCM | 0.998 / 0.999 | 0.922 / 0.924 | 0.0 / 0.0 | 2 / 2 | passes |
| convCM | 0.999 / 0.999 | 0.938 / 0.938 | 0.0 / 0.0 | 2 / 2 | passes |
| arp | —— / 1.000 | —— / 0.970 | — / 0.0 | – / 3 | passes |

Each cell gives the value at $N = 1200$ and 1440. Every column depends on $\pi$ and $(n, t) = (15, 3)$. The widest block is the widest range in the finest partition of the frame into consecutive ranges that $\pi$ maps onto itself, normalized by $N$; reach is $\max |\pi(i) - i| / N$. “positions over t” is the percentage of the $N - B + 1$ burst starts where some codeword receives more than $t$ errors, at $B = 8n = 120$; “worst load” is the largest codeword load over all of them. A1 fails when the widest block is below one-quarter of the frame. This separates two bands thirtyfold apart (Fig. 1); any threshold between them yields the same partition. Rows are ordered by worst load at $N = 1200$. Since ARP is undefined there, the second length is used. One permutation per method is generated at each length; srandom uses a fixed seed, while random and freqRandom are redrawn per call, so their structural columns describe individual draws. Across 100 seeded draws at $N = 1200$, their widest-block values remain 1.000 and 0.033, respectively; thus, neither A1 verdict depends on the draw.

### *S1.1. Admissibility in Full*

Provenance asks where a method’s structure and parameters come from. A second question is which failure mode the method was designed to address. A benchmark that does not state which failure mode it injects may rank methods on a task some were not designed for, with no sign in the results: the method produces a valid permutation, passes every verification, and scores near zero.

Table S2 states the responses with the condition that selects each: a difference whose effect on the score has a closed form is corrected; one that restricts where a method is defined is stratified; one that makes the benchmark’s question unanswerable is a scope statement. Admissibility follows from the scope of the experiment, which this suite fixes by three conditions. S1: the impairment is a burst contiguous in transmission order; S2: a single interleaving stage; S3: one block FEC code of known $(n, t)$ with a defined error unit. The code and impairment attributes behind the three conditions are listed with the protocol (Section X). A1 follows from S1 and S2: the permutation $\pi$ must be able to carry a symbol across the frame. A2 follows from S3: it must act on the code’s error unit. Both are decidable from a method’s definition before any simulation. Checking A1 takes one pass over $\pi$.

TABLE S2: RESPONSES TO A STRUCTURAL DIFFERENCE BETWEEN METHODS

| Difference | Response | Condition for that response | Instance in this study |
| --- | --- | --- | --- |
| Frame extension (bandwidth efficiency $BE < 1$; Section VI-B) | Normalize | The effect on the score has a closed form | $C_{NN}$ (Section VI-B) removes the diluted-noise credit; BE enters the composite RES score separately as the rate cost |
| Restricted parameter domain | Stratify | The method is defined on some evaluation cells and not others | ARP is reported at the eight lengths where its parameters are published and not run elsewhere |

| Difference | Response | Condition for that response | Instance in this study |
|---|---|---|---|
| Permutation confined below the burst scale | Declare out of scope | The difference makes the question the benchmark asks unanswerable for the method | freqDeterm and freqRandom (Section III-D) |
| Permutation below the code’s error unit | Declare out of scope | As above, the suite would rank the family backwards rather than merely low | bit-level interleavers under a symbol-oriented code (Section III-D) |

*A1 is measurable from the permutation alone.* Decompose the frame into the unique finest partition of consecutive π-invariant ranges. If the widest range has width $w_{max}$, every displacement is at most $w_{max}$-1. Narrow blocks indicate confinement, whereas a single frame-wide block rules out confinement to a proper consecutive invariant range but does not guarantee strong mixing. Recover the partition in one pass by tracking the running maximum of π(1:i) and ending a block whenever it equals i. A1 fails when the widest block is below one-quarter of the frame; Table S1 gives the widest block, the reach, and the load under a burst of 8n for every method at N = 1200 and 1440. Width is reported instead of block count because one singleton plus another block spanning 99.9% of the frame is not meaningfully confined.

At N = 1200, two of the twenty-five methods defined there are confined (Table S1): freqDeterm and freqRandom move a symbol by at most 3.3% of the frame, and the other twenty-three span it. The shared implementation applies the permutation within each OFDM symbol and leaves the symbol index unchanged, so no symbol exchanges data with any other.

*Frequency interleavers are confined by design.* Frequency interleaving addresses frequency-selective fading within a symbol and is deployed with a time interleaver that spans symbols [51]; alone, it cannot spread a contiguous time-domain burst, which lands in ten codewords with fifteen errors in the worst (Table S1).

*Reach against load.* A burst of 8n drives some codeword past capacity at every start position for the two frequency interleavers and equally for diagonal, spiral, and further methods that span the frame, eight at N = 1200 and seven at N = 1440 (Table S1, Fig. 1). Worst-case load thus cannot separate methods that answered badly and those that could not be asked. The widest block separates the two groups, a factor of thirty apart, at any threshold between them. It returns the same partition at N = 1200 and N = 1440, whereas the load columns change with length (goldenRP overloads a codeword at every start position at one length and at none at the other).

A scope criterion must be a property of the method and not of a method at a length, or the admitted field would change with the grid. The criterion is necessary only: a frame-spanning permutation can still move most symbols locally, which the load statistics of Section VI-G measure. At both lengths, only seven methods keep a burst of 8n within capacity at every start position (Table S1).

*A2 excludes a family the method field does not contain.* Under RS over $GF(2^m)$, a burst of b contiguous bits damages at most $\lceil b/m \rceil + 1$ symbols, whereas a bit permutation scattering those bits damages up to b. A bit interleaver would score high on every spreading metric here yet raise the error rate, so the suite would rank the family in reverse; A2 is therefore checked first.

*Response to an A1 or A2 failure.* The scope is declared, and the method is kept. This suite evaluates interleavers that spread time-domain bursts across the codewords of a block FEC, at the granularity of its error unit. The two frequency interleavers are outside that scope; they are scored, and their results are released under that heading. The scope does not remove the worst-scoring methods: several in-scope methods trail the random interleaver in RES by more than the two frequency interleavers do and remain in the validation.

*Admitting a method that fails A1 or A2 is not a conservative error.* Two methods outside the population are influential points in any statistic over the field, extreme and on-trend for some metrics, off-trend for others. The ablation of Section VIII-F measures the consequence for a correlation over roughly twenty methods: the leading metrics barely move, individual coefficients move in both directions, and the verdicts of three metrics change. Because the distortion has no sign, admissibility is settled from the structure before the campaign. The same two methods also enter the standardization underlying RES, reported there.

## *S2. Full Verdict Table*

Table III of the article with the two columns it omits: the same within-length statistic on raw trials (1 tr.) and the variance ratio D of criterion C3b.

TABLE S3: EVERY METRIC BY VERDICT, WITH THE PER-TRIAL ASSOCIATION AND C3B

| Metric | class | $\lvert\rho\rvert$ | pass | IQR | 1 tr. | D | C2 | C4 | C5 | verdict | basis |
|---|---|---|---|---|---|---|---|---|---|---|---|
| $\Delta_G$ | a post., n | 0.924 | 8/8 | 0.042 | 0.721 | 2.6 | y | y | y | Rec | |
| $\eta_{ES}$ | a post., n | 0.924 | 8/8 | 0.043 | 0.612 | 1.7 | y | y | y | Rec | weaker per trial than ΔG |
| giniLoad (B = 12n) | a priori, n | 0.898 | 8/8 | 0.066 | — | det. | y | y | y | Rec | |
| esLoad (B = 12n) | a priori, n | 0.881 | 8/8 | 0.132 | — | det. | y | y | y | Rec | the design-time counterpart of ηES |
| excessLoad (mean over $\mathcal{B}$) | a priori, (n,t) | 0.872 | 8/8 | 0.059 | — | det. | y | y | y | Rec | graded counterpart of overT |
| meanMaxCW (B = 24n) | a priori, n | 0.862 | 8/8 | 0.060 | — | det. | y | y | y | Rec | |
| $S_{ECC}$ | a post., (n,t) | 0.841 | 8/8 | 0.073 | 0.666 | 3.7 | y | y | y | Rec | the capacity margin ΔG can’t express |
| $\Delta_{BS}$ | a post., n | 0.817 | 8/8 | 0.098 | 0.305 | 2.0 | y | y | y | Rec | read on cell means only |
| maxErrCW (B = 24n) | a priori, n | 0.720 | 8/8 | 0.110 | — | det. | y | y | y | Rec | a bound, not an average |
| $\eta_{sep}$ | a priori, agn. | 0.676 | 8/8 | 0.092 | 0.566 | det. | y | y | y | Rec | cheapest proxy |
| $B_{guar}$ | a priori, (n,t) | 0.521 | 8/8 | 0.092 | — | det. | y | y | y | Rec | a guarantee, not a rate |
| $sep_{min}$ | a priori, agn. | 0.455 | 8/8 | 0.112 | 0.292 | det. | y | y | y | Rec | bounds the mean of ηsep below |
| cvLoad (B = 24n) | a priori, n | 0.761 | 8/8 | 0.299 | — | det. | y | y | n | NR | non-monotone in B |
| overT (B = 12n) | a priori, (n,t) | 0.751 | 8/8 | 0.168 | — | det. | y | y | n | Ret | retained with its spread |

| Metric | class | $\lvert\rho\rvert$ | pass | IQR | 1 tr. | D | C2 | C4 | C5 | verdict | basis |
|---|---|---|---|---|---|---|---|---|---|---|---|
| LE | a priori, agn. | 0.584 | 8/8 | 0.103 | 0.390 | det. | n/a | y | y | WD | constant in π by Lemma 2 |
| $U_{ECC}$ | a post., (n,t) | 0.583 | 8/8 | 0.098 | 0.356 | inv.† | n/a | y | y | WD | reports the frame extension |
| APSR | a priori, agn. | 0.318 | 5/8 | 0.112 | 0.389 | ≈1400 | n | y | y | Disc | rests on single methods |
| $V_{ECC}$ | a post., (n,t) | 0.297 | 4/8 | 0.457 | 0.336 | 0.78 | n | n | n | Disc | also fails C3b, C4 and C5 |
| $S_{sf}$ | a priori, n | 0.260 | 2/8 | 0.171 | 0.184 | det. | n | y | n | Disc | feasibility threshold only |
| $S_{new}$ | a priori, agn. | 0.218 | 1/8 | 0.139 | — | det. | n | y | y | Disc | stable across lengths and regimes |
| $adj_{min}$ | a priori, agn. | 0.189 | 0/8 | 0.215 | 0.189 | det. | n | y | n | Disc | |
| $adj_{\gamma}$ | a priori, agn. | 0.187 | 0/8 | 0.135 | — | det. | n | y | y | Disc | stable across lengths and regimes |
| $adj_{CV}$ | a priori, agn. | 0.179 | 0/8 | 0.124 | 0.128 | det. | n | y | y | Disc | stable across lengths and regimes |
| $\Lambda_S$ | a priori, agn. | 0.175 | 0/8 | 0.131 | — | det. | n | y | y | Disc | stable across lengths and regimes |
| $S_{factor}$ | a priori, agn. | 0.155 | 0/8 | 0.145 | 0.104 | det. | n | y | y | Disc | |
| $S_{ach}$ | a priori, agn. | 0.097 | 0/8 | 0.127 | — | det. | n | mix | y | Disc | sign not constant |
| $S_{avg}$ | a priori, agn. | 0.095 | 0/8 | 0.291 | — | det. | n | mix | n | Disc | sign not constant |
| $\alpha_{He}$ | a priori, agn. | 0.059 | 0/8 | 0.156 | — | det. | n | mix | n | Disc | sign not constant |
| $\gamma$ | a priori, agn. | 0.053 | 0/8 | 0.131 | — | det. | n | mix | y | Disc | sign not constant |
| $\beta_{He}$ | a priori, agn. | 0.028 | 0/8 | 0.138 | — | det. | n | mix | y | Disc | sign not constant |

$|\rho|$ is the Spearman correlation with RES on within-length (method, length) cell means, Fisher-z combined over lengths and averaged across eight conditions. *pass* counts conditions clearing $\theta = 0.30$ (C2: ≥6/8); C4 requires sign retention in all eight. IQR is the IQR of per-length correlations (C5; threshold 0.15). 1 tr. is the same within-length statistic on raw trials, for contrast only; an em dash denotes no per-trial analogue (a load statistic at a declared burst length or one computed from the permutation after the campaign). D is the between-/within-cell variance ratio (C3b), median across eight conditions; it is related to, but not equal to, the intraclass correlation [59]. *det.* denotes no realization variance for any in-scope method except random, which redraws its permutation each frame. Through random alone, every a priori metric has a finite D; only APSR's D (~1400) is reported, its spread being large enough to matter. LE remains constant even for random (Lemma 2), so its D is undefined; $U_{ECC}$ is invariant (*inv.*), since its numerator is the total error count and its denominator depends only on interleaved length (Section VIII-F). C1 (design-time availability) is yes for all a priori and no for all a posteriori metrics; so it is omitted; a no marks the stage at which a metric is read, not a defect. C3a holds by definition for all a priori metrics; a posteriori metrics require a sampled channel realization. C2 is not applicable (n/a) to LE and $U_{ECC}$: within a length, both vary only through frame extension, so their $|\rho|$ is the padding contrast. LE is constant in π (Lemma 2 of the article), and the numerator of $U_{ECC}$ is the error count of the trial; both are withdrawn. All entries satisfy C6. Retained-metric roles follow Section V-E and are listed in Section VIII-G. Rec = recommended; Ret = retained with across-length spread; NR = not recommended at any tested B; WD = withdrawn; Disc = discarded. Common support ($N > 24n$; in-scope methods only): 1012 cells over 44 common-grid lengths and 120 cells over five standards-grid lengths. Design-time metrics are evaluated at the burst length stated in the metric column, and excessLoad as its mean over $\mathcal{B} = n\cdot\{1, 2, 4, 8, 12, 16, 24\}$ (Section VI-G of the article); Section VIII-C checks this length on the standards grid, which was not used for its selection.

## *S3. Sensitivity of the Validation to Its Choices*

Table III of the article read under each alternative of Section VIII-F; the verdicts that change are also listed in that section.

TABLE S4: SENSITIVITY OF THE VALIDATION TO ITS CHOICES

| Alternative | $\Delta_G$ / $\eta_{ES}$ / giniLoad | Other metrics | Verdicts that change |
|---|---|---|---|
| the two out-of-scope methods admitted | within 0.006, order kept | overT (B = n) +0.188, cvLoad −0.160, $S_{avg}$ +0.136, APSR +0.131, $\Delta_{BS}$ −0.107 | APSR and $S_{sf}$ pass C2 (8/8, 6/8); $S_{sf}$ also C5; $\Delta_{BS}$ fails C5; cvLoad last of the design-time statistics |
| $\theta = 0.25$ | unchanged | — | APSR passes C2 (8/8) |
| $\theta = 0.40$ | unchanged | — | none; $sep_{min}$ at 7/8 |
| C5 threshold 0.13 | unchanged | — | esLoad fails C5 and is not recommended |
| C5 threshold 0.17 | unchanged | — | overT passes C5 and is recommended |
| target without the floor on CR | within 0.009 | cvLoad 0.030, the largest | APSR passes C2 (6/8, at 0.326) |
| RES standardized over all rows | within 0.003 | within 0.003 | none |
| target CR alone | 0.908 / 0.919 / 0.893 | LE 0.25, $U_{ECC}$ 0.25 | LE and $U_{ECC}$ fall below θ (1/8, 2/8) |
| target: decoded error rate, with no floor, no $C_{NN}$, no standardization | 0.886 / 0.924 / 0.879 | LE 0.21, $U_{ECC}$ 0.21 | LE and $U_{ECC}$ fall below θ (0/8 each); $sep_{min}$ at 6/8 |
| methods that do not extend the frame | 0.944 / 0.948 / 0.921 | APSR 0.127, $adj_{CV}$ 0.074, $\Lambda_S$ 0.302 (4/8); LE and $U_{ECC}$ undefined | none among retained metrics |
| one in-scope method left out | [0.914, 0.933] / [0.916, 0.935] / [0.885, 0.914] | APSR 0/8 without spiral; 8/8 without any one of S, diagonal, hierarchical, multi-D block, prime | none among retained metrics |
| one method family left out (five families, see note) | [0.906, 0.928] / [0.898, 0.931] / [0.888, 0.902] | $\eta_{sep}$ 0.402 and $sep_{min}$ 0.299 without the block lineage | $sep_{min}$ fails C2 (4/8) without the block lineage |
| trials with mean load above t (69–80%) | 0.902 / 0.905 / 0.883 | — | — |
| trials with a mean load at or below t | 0.942 / 0.933 / 0.899 | — | — |
| each load statistic read as its mean over the burst set $\mathcal{B}$ | giniLoad 0.911 (IQR 0.041); in the five further campaigns 0.803 to 0.925, above B = 12n in two | esLoad 0.880 (IQR 0.046), meanMaxCW 0.783, maxErrCW 0.598, overT 0.671 (IQR 0.198), cvLoad 0.508; excessLoad is read this way in Table III (0.872), against 0.827 at B = 12n | none; overT still fails C5 |
| each load statistic at the burst of the single regime, B = round(νN), averaged over the five densities | giniLoad 0.896 | excessLoad 0.877, esLoad 0.855, meanMaxCW 0.858, maxErrCW 0.744, overT 0.538, cvLoad 0.822 (IQR 0.122) | cvLoad passes C5; the burst is that of one regime, so the reading is not design-time |
| failCW, the expected share of codewords a burst pushes past t (scored here only) | — | 0.589 at B = 12n and 0.091 at B = 24n, IQR 0.38 to 1.34; 0.761 (IQR 0.270) as a mean over $\mathcal{B}$; 0.077 under the single-burst regime | fails C5 at every reading; not carried into Table III |

Each entry is read against Table III, where $\Delta_G$, $\eta_{ES}$, and giniLoad (B = 12n) stand at 0.924, 0.924, and 0.898. Each row changes under the noted alternative; verdicts of Table III stand otherwise. “Within x” is the largest change of any of the three. Verdicts are those of C2, at least six of eight conditions clearing θ, and C5. A dash marks a quantity not separately reported. The five families follow the structure-source column of Table I: the block lineage (block, matrix, snake, helical, helicalScan, diagonal, spiral, latinSquare, S, blockCM, multi-D block, hierarchical), the convolutional pair, the turbo-code and algebraic constructions (goldenRP, srandom, turbo, algebraic, drp, prime, and arp on the standards grid), the pseudo-random pair (random, chaotic), and time. The two rows on trials split the in-scope trials by the mean load per codeword. The last three rows read the load statistics at burst lengths other than those of Table III; the B-parameterized values are those of the scorecard columns (Section VIII-C of the article). Every alternative covers all thirty metrics of Table III; excessLoad and the four quantities from the literature change no verdict under any of them.

## *S3.1. The Readings in Full*

*Sensitivity.* Table S4 reads Table III under the alternatives as another admissible field, threshold, target, standardization set, method field, or operating point. Three leading metrics move by at most 0.038 under any of them, and few verdicts change. Admitting the two out-of-scope methods lets APSR and $S_{sf}$ pass C2 and $\Delta_{BS}$ fail C5; $\theta = 0.25$ or a target without the floor lets APSR pass C2; a C5 threshold of 0.13 or 0.17 changes the verdict of esLoad or overT; against CR alone or the decoded error rate, LE and $U_{ECC}$ fall below $\theta$; and without the block lineage, $sep_{min}$ fails C2. No other verdict changes under the alternatives of Table S4; excessLoad and the four quantities from the literature keep theirs under every alternative.

*Sensitivity to the admissibility rule. The screen of Section III-D* withholds two methods, and Table III is reported under both fields for a reader who rejects the rule. Admission moves coefficients in both directions, so neither version is the conservative one; a criterion met under one admissible set only, such as the C5 of $\Delta_{BS}$, is reported with that set named.

*Sensitivity to $\theta$.* The main claims are stable from $\theta = 0.25$ to 0.40: a design-time load statistic at about 0.97 of $\Delta_G$, the distributional form of a load statistic outranking its extremal form within one family, the two verdicts changed by the unit of analysis, and the absence of demonstrated association for $S_{factor}$.

*Sensitivity to the C5 threshold.* A value equal to the threshold passes. The interquartile ranges of the metrics passing C2 leave a gap from esLoad (0.132) to overT (0.168; cvLoad is at 0.299), and no verdict changes for a threshold in [0.132, 0.168). Below it esLoad fails C5; from 0.168 overT passes it, so its verdict is reported under both readings. At 0.15, esLoad is inside by 0.018.

*Sensitivity to the dilution correction.* By Lemma 1, the realized density of method j relative to a BE = 1 reference in the same trial is $BE_j$ exactly, because $\kappa$ cancels in the ratio; across every (method, length) of the multi-burst common-grid sweep, the identity holds to $2.4 \cdot 10^{-15}$. $C_{NN}$ is therefore the dilution itself, and Section VI-B measures the one advantage that is not a dilution. Removing the correction changes CR by up to 2.5 per cent for the five extending methods and by less than 0.1 per cent for the others.

*Sensitivity to $\kappa$.* Every regime realizes its target, so $\kappa$ is the rounding of the injected count, between 0.995 and 1.003 (Section VII-B). Removing $\kappa$ alone, by recomputing CR with $C_{NN} = BE_j$ and restandardizing, moves no method’s mean RES by more than 0.0021 and keeps the within-length order of cell means to a rank correlation of at least 0.997.

*Sensitivity to the floor.* The floor on CR changes how the censored methods compare (Section IX) and does not change the verdict of any retained metric; APSR, discarded, would pass C2 (Table S4).

*Sensitivity to the standardization set.* RES is a weighted sum of CR and BE standardized over the (method, length, noise) cells of one condition, so a z-score is relative to the field evaluated together. Table III and every verdict reported here standardize over the in-scope set of Section III-D. The simulation standardized over every row of a condition, and that alternative is read here and in Table S4 as a sensitivity, not as a second main analysis. The change shifts the mean RES by up to 0.088 and barely moves the metric correlations, far less than changing the methods entering the correlation (Table S4, first row). So, a benchmark states which methods were standardized together.

*Sensitivity to the target, the field, and the operating point.* Against CR alone, the leading metrics hold while LE and $U_{ECC}$ fall, so the association of them was the rate term. Against the decoded error rate itself, with no floor, no dilution correction, and no standardization, the three leading metrics stand at 0.886, 0.924, and 0.879; every recommended metric keeps its C2 pass; LE and $U_{ECC}$ clear $\theta$ in no condition; and the per-length interquartile ranges of the recommended metrics change by at most 0.054 ($S_{ECC}$), none crossing 0.15. The ratio of giniLoad to $\Delta_G$ is 0.984 [0.926, 1.014] against CR and 0.991 [0.935, 1.021] against the decoded error rate. The validation, therefore, does not rest on the composite this paper declares. On the methods that do not extend the frame, BE is constant. Hence, within a condition where RES is an increasing affine function of CR, the correlation no longer depends on the standardization set, and the leaders rise.

## *S4. Health Validation Procedure*

The checks below are blocking: a campaign failing any of them is not quotable, whatever its results. They are ordered so that a failure of an earlier check explains any later one, and each is stated with what it cannot detect.

*H0, condition inventory.* The number of condition files present equals the number declared. A missing condition changes the denominator of every cross-condition test silently. Cannot detect: a condition present but empty.

*H1, cell occupancy.* Every (method, length, noise) cell carries the declared number of replicates. Cannot detect: replicates present but not independent.

*H2, pairing integrity.* Row i of one method is trial i of every other, verified against a column identical across methods. Counts cannot detect a rotated method block, which leaves every total correct and destroys the pairing.

*H3, length resolution.* The number of distinct realized lengths equals the number designed. An arithmetic grid can collapse under a block code, leaving the counts correct and the bootstrap without a resampling domain. If the design grid was not recorded, the check cannot be performed and fails.

*H4, field integrity.* Every per-trial field has the same length and no unexpected non-finite values. Field-wise extraction that skips non-finite entries leaves one field shorter than the rest and silently offset against them.

*H5, KPI reconstruction.* Recompute the composite from the raw columns and compare it with the stored values. Only this check detects a stored KPI standardized over a different method set; no count-based or completeness check can see it.

*H6, method field.* The method labels are the declared set, and any numeric method code carries its name mapping in the file; sort order is not relied on because it agrees in count with any permutation of itself.

*Every blocking check must be shown able to fail.* A self-test damages the data on purpose, once per check, and requires the check named for that damage to object; a blocking check enters the procedure only with such a self-test entry.

*The verdict has three states.* The output is quotable, quotable with the named caveats, or not quotable. A percentage of checks passed would average a failure of pairing against a success of file counting. The caveats are carried into the results.

## *S5. Audit Details for ARP and DRP*

The details of Section III-C that settle the two reconstructions.

*Derived ARP.* Searched exhaustively under the published constraints [19], [50] at the seventeen block sizes tabulated in IEEE Std 802.16-2017 [50], the offsets that maximize the minimum spatial distance of [19] are (0, 0, 0) at eleven, so a derived ARP would enter the benchmark as a second relative-prime interleaver under a standard’s name, the contamination of Section III-A. It would also be selected by a different criterion: the published table was chosen by turbo minimum Hamming distance [19], a property of the constituent convolutional codes with no counterpart in a Reed–Solomon burst channel.

*DRP reconstruction.* The dither period $W = R$ is a divisor of $N$ drawn from $\{4, 8, 16\}$ by the rule of [18], and the stride $p$ and the dither vectors are searched from a fixed seed to maximize the smallest $S_{new}(i, j)$ of equation (S2). The search settings are part of the released code (Section VII), so every DRP permutation used in the article can be regenerated.

## *S6. Repair of Gilbert–Elliott Masks*

A Gilbert–Elliott mask is redrawn up to 50 times until its error count lies within half a bin ($\pm 0.011$) of its target density. When no draw lands there, the closest of the fifty is brought into the band by adding or removing errors one at a time at the edges, so no isolated error is introduced (Section VII-B). This applies to 3.9% of masks at $e_B = 1.00$ and 2.2% at $e_B = 0.70$.

Over the common grid, the repair moves a mean of 5.9 and 5.0 symbols, 1.7% and 1.3% of the mask’s error count, and the pooled run-length distributions before and after it differ by a Kolmogorov–Smirnov distance of 0.009 and 0.005. The distance summarizes the perturbation the repair introduces; it is not a hypothesis test and does not establish that the repaired masks follow the Gilbert–Elliott sampling law exactly.

## *S7. Definitions and Proofs Moved From Section VI*

Worked example (Section VI-A), Lemma 2 (Section VI-C), the clean region of Section VI-B, and the eight quantities scored and not retained (Section VI-H), with their equations numbered (S1) to (S4).

*Worked example.* Take $N = 6$ and $\pi = (1, 4, 2, 5, 3, 6)$. In the gather form, the transmitted frame carries source symbols in that order, so $\pi^{-1} = (1, 3, 5, 2, 4, 6)$. The gaps between consecutively transmitted symbols are $|4-1|$, $|2-4|$, $|5-2|$, $|3-5|$, and $|6-3|$: 3, 2, 3, 2, 3, so $adj_{min} = 0.40$ and $adj_{CV} = 0.211$. The separations between the destinations of consecutive source symbols are $|3-1|$, $|5-3|$, $|2-5|$, $|4-2|$, and $|6-4|$: 2, 2, 3, 2, 2, so $\mu_{sep} = 2.2$ and $\eta_{sep} = 2.2/2.5 = 0.88$, as normalized by $(N - 1)/2$.

*Clean region.* Because the mask is zero-extended on the right, the last $N_{interleaved} - N_{encoded}$ transmitted positions of an extended frame remain uncorrupted—an advantage the density-based $C_{NN}$ is not designed to account for. Exact checks confirmed that the number of message symbols corrupted by a burst of length $B$ is deterministic in its start. If $C_{NN}$ takes back the whole advantage, its mean over each valid start is $B \cdot BE$. At each extending method’s worst frame extension in the campaign ($N=60$, $BE=0.833$ or $0.952$; Fig. S1(a) reports campaign means), the largest deviation from $B \cdot BE$ across the five methods is 0.98 of a symbol, with both signs, for bursts of 16 and 32 symbols. $C_{NN}$ thus charges back the clean region with dilution to within the resolution of an integer count.

Lemma 2, proof. Each value occurs exactly once in $\pi(1) \ldots \pi(N)$, so the edge set $\{\pi(i), \pi(i+1)\}$ makes the graph a Hamiltonian path on the $N$ symbol values for every $\pi$: every vertex has degree 2 except the two endpoints, of degree 1, and no edge repeats. Thus

$$tr(L^2) = \Sigma_i \, d_i^2 + \Sigma_{i \neq j} \, A^2_{ij} = [4(N-2) + 2] + 2(N-1) = 6N - 8 \textit{ and } LE = (6N - 8)/N^2.$$

The implementation reproduces the closed form to machine precision over the identity, the reversal, a rotation, and random permutations at $N = 6, 50, 300, 1200$, and $1201$, returning one distinct value per length. The graph this definition builds is isomorphic for every permutation of a given length, so no invariant of it can separate interleavers. C2 is therefore not applicable to LE at any $N$, and the association Table III reports for it is with the frame length. An edge between $i$ and $\pi(i)$ would vary with $\pi$ only through its cycle type, which a burst channel does not act on (Section VIII-E).

Dispersion $\gamma$ is the quality measure of [28], the number of distinct displacement pairs a permutation realizes over the number of unordered pairs of positions,

$$\gamma = \frac{|D|}{N(N-1)/2}, D = \left\{\left(b - a, \pi^{-1}(b) - \pi^{-1}(a)\right) : a < b\right\} \tag{S1}$$

so $1/(N - 1) \leq \gamma \leq 1$. The implementation was checked against the values [28] itself reports, $\gamma \approx 0.81$ for random permutations and $\gamma = 1$ for Welch Costas arrays, before it was scored. $S_{new}$ is the spread of the interleaver literature [27], the L1 form,

$$S_{\text{new}} = \min_{i \neq j} \left( \left| \pi^{-1}(i) - \pi^{-1}(j) \right| + |i - j| \right) \tag{S2}$$

distinct from $S_{factor}$, which minimizes an L2 distance on the same point set (Section VI-C). $S_{ach}$ is the separation an S-random construction attains rather than the one it targets, the largest threshold for which the two-sided implication of [46], [47] survives, as [27], [56] compute it for a given permutation,

$$S_{\text{ach}} = \max \left\{ s : \min_{1 \leq d < s} m(d) \geq s \right\}, m(d) = \min_{i} \left| \pi^{-1}(i+d) - \pi^{-1}(i) \right| \tag{S3}$$

So, the declared threshold is known for one method, while the attained one is defined for all of them. $\text{adj}_\gamma$ is $\gamma$ on adjacent pairs only, the quantity the released suite computes as its dispersion factor; it also discards the sign of the displacement.

$$\text{adj}_\gamma = \frac{|A|}{N-1}, A = \left\{ \left| \pi^{-1}(v+1) - \pi^{-1}(v) \right| : v = 1 \ldots N-1 \right\} \tag{S4}$$

It is scored because the released suite computes it. All four are a priori, code-agnostic, and stable across lengths, and none reaches the declared association threshold. What is measured is association with block-code recovery from a burst, not adequacy for the objectives they were introduced for. $S_{new}$ is in current use as the minimum interleaving distance of [1], which adds its multiplicity to separate interleavers sharing one minimum, the rule that also selects DVB-T2 channel interleavers [55]; that multiplicity is scored below, and the concern behind it is tested by P2 (Section VIII-D). Short-cycle counts and the connection index of [26] describe the Tanner graph of an iterative decoder and have no counterpart under bounded-distance decoding.

Four quantities from the literature, found in a search for counterparts of the suite, are scored as well. The span of a symbol is $S(i) = \min_{j \neq i} (|\pi^{-1}(i) - \pi^{-1}(j)| + |i - j|)$, whose minimum is $S_{new}$ of (S2). $\Lambda_S$ is the multiplicity of that minimum, the share of symbols whose span equals $S_{new}$, which [1] and [55] minimize once $S_{new}$ is fixed and [56] counts over pairs. $S_{avg}$ is the mean span over $\sqrt{(2N)}$, the bound of [27] on $S_{new}$; [55] designs on the whole span histogram. $\alpha_{He} = \gamma \ln S_{new}$ and $\beta_{He}$ are the two metrics of [57]. $\beta_{He}$, introduced for trellis termination of a turbo code, is the smallest summed distance of a symbol and its image from the end of the block, divided by N. All four are a priori and code-agnostic, and none reaches the declared association threshold (Table III).

## *S8. Further Campaigns: Design and Stability Details*

The design of the five further campaigns of Section VIII-H and the full reading of their across-length stability.

The verdicts above belong to one configuration (Section V-G). Five further campaigns measure which of them move, each a configuration of its own and analyzed as in Section VIII-A. Two change n: RS (31, 21) over $GF(2^5)$, $t = 5$, and RS (24, 16), $t = 4$, shortened from RS (31, 23). The permutations of the n-dependent constructions are tabulated by length, so each runs on a grid sharing no length with another: $N = 124m$ for $m = 1, \ldots, 24$ except 15 (23 lengths, 124 to 2976), and 28 lengths $N = 24c$ from 144 to 2952. ARP is defined at none of these lengths, and the four regimes are the four conditions. Two keep $n = 15$ and change t: RS (15, 11), $t = 2$, and RS (15, 7), $t = 4$, with the message length set so that the encoded lengths, and with them every permutation, are those of the primary campaign; both grids are run, ARP on the standards grid, for eight conditions. The fifth repeats RS (15, 9) with the density band moved from $[0.90, 1.34]\tau$ to $[0.50, 0.90]\tau$, so the mean load per codeword, 1.5 to 2.7, lies below t. All five keep the 35 runs per cell, five densities, and in-scope standardization of Section VII; hold 3.95 million trial records together; and pass the blocking health checks of Section S4. One difference from Section VII-C is deliberate: the substituted error values are drawn once per trial and shared by every method, as the positions already were. Where two methods give the same permutation (Table I), their cells are therefore identical. With one member of each such pair left out at every length (time, and at $n = 31$ and 24 also block and convolutional), the fourteen metrics that pass C2 in Table III and are not withdrawn (twelve recommended, overT retained, cvLoad not recommended) move by at most 0.021 in $|\rho|$ and keep their C2 verdicts, and the ratio of giniLoad to $\Delta_G$ moves by at most 0.007. In this reduced field, C5 fails for $\text{sep}_{min}$ at $t = 2$ (IQR 0.153) and at RS (24, 16) (0.175) and holds for $\eta_{sep}$ at RS (24, 16) (0.108); among the discarded metrics, $\text{adj}_{CV}$ clears C2 at RS (31, 21) (0.321, three of four conditions). Table IV reports the full field. Each design-time statistic is read at the multiple of n at which Table III reads it, so the specification is tested and the burst length is not chosen again (Table IV).

Stability depends more on n than on t. At $n = 15$, the C5 verdicts of Table III are reproduced at $t = 2$ and $t = 4$ with one exception, $\Delta_{BS}$ at $t = 2$ (IQR 0.178). Where n changes, they are not: seven of the fourteen fail C5 at RS (31, 21) (meanMaxCW, $S_{ECC}$, maxErrCW, $\eta_{sep}$, $B_{guar}$, $\text{sep}_{min}$, overT) and two at RS (24, 16) (esLoad 0.155, $\eta_{sep}$ 0.153), while cvLoad, which fails C5 in Table III, passes at both. Fewer lengths alone do not explain it: of 2000 random sets of 17 of the 44 common-grid lengths of Table III, at most 3.2% give an IQR above 0.15 for any recommended metric other than $\text{sep}_{min}$, which is close to the threshold already.

Part of the effect follows from the number of codewords per frame, which n sets at a given N: on the common-grid conditions of Table III restricted to 28 to 96 codewords, the range RS (31, 21) covers, the spread of $S_{ECC}$, $B_{guar}$, and $\text{sep}_{min}$ rises to 0.13 to 0.17, while that of meanMaxCW, maxErrCW, and $\eta_{sep}$ stays below 0.11. A change of t moves the failure threshold on an unchanged partition; a change of n changes the partition. This is a partial explanation in the tested configurations, not a general invariance in t. The preferred burst length moves as well: the maximum of giniLoad lies between 8n and 24n, always within 0.021 of 12n, and that of esLoad between 4n and 24n; excessLoad, read over $\mathscr{B}$, needs no such choice.

## *S9. Code and Impairment Attributes a Benchmark Declares*

The attribute table of the test procedure (Section X, step 1).

TABLE S5: Code and Impairment Attributes a Benchmark Declares

| Attribute | Values | What it changes in the evaluation | This study |
|---|---|---|---|
| Code structure | block; convolutional or stream | a codeword partition exists only for a block code, and the n-aware and (n, t)-aware cells need it | block, RS (15, 9); (15, 11), (15, 7), (31, 21) and (24, 16) in Section VIII-H |
| Error unit | bit; m-bit symbol | which permutations are admissible (A2): a permutation must act on the unit the decoder counts | 4-bit symbol over $GF(2^4)$; 5-bit over $GF(2^5)$ in Section VIII-H |
| Decoding rule | hard-decision bounded distance; errors-and-erasures; soft-decision or iterative; memory-aware | the failure rule: more than t errors; 2e + s above 2t; not a function of the count, so the (n, t)-aware metrics lose their meaning; a memory-aware decoder can use a burst instead of having it dispersed [5] | hard-decision, bounded distance |
| Miscorrection | probability that a word beyond t is decoded to a wrong codeword | an outcome term set by the error pattern, invisible to every count-based metric and largest at small t | t = 3; about 0.09 by the sphere-volume estimate; 0.36 and 0.017 at t = 2 and 4, 0.004 and 0.009 at RS (31, 21) and RS (24, 16) |
| Encoding and outcome | systematic or not; outcome over message or all symbols | with a systematic code and a message-symbol outcome, where an interleaver places message symbols matters wherever positions are hit unequally | systematic; message symbols |
| Interleaving stages | one; several (inner and outer) | S2: the metrics score one permutation | one |
| Domain | time; frequency; time–frequency | S1: a frequency interleaver addresses another impairment | time |
| Burst geometry | one-dimensional contiguous; cyclic; multidimensional clusters [42] | S1: the metrics score a run in transmission order | one-dimensional, contiguous |
| Burst structure | single contiguous; several; two-state Markov; finite-state fading | the condition axis of the validation | four regimes (Section VII-B) |
| Burst scale | load per codeword $n\nu$ against t | whether the guarantee or the overload side of t is tested; metrics can behave differently on the two | $n\nu$ = 2.70 to 4.02 (0.9t to 1.34t); 0.5t to 0.9t in Section VIII-H |
| Burst start | uniform over the frame; fixed relative to codeword boundaries | the design-time load statistics average over every start; a burst with a known start needs the value at that start | uniform |
| Corruption within a burst | every symbol (eB = 1) or part of them (eB < 1) | one long error run or many short ones | $e_B$ = 1.00 and 0.70 |
| Error values | distribution; shared across methods or not | a per-method draw adds a zero-mean term to paired differences (Section VII-C) | a random value other than the sent symbol, drawn per method; shared across methods in Section VIII-H |
| Frame boundary | bursts wrap or cross frames; confined to one frame | positions near non-wrapping frame ends are hit less often | confined, no wrap |
| Side information | none; erasure flags from channel state, an inner code, or a checksum | with erasure flags, an RS codeword (minimum distance 2t + 1) survives e errors and f erasures whenever $2e + f \leq 2t$, so up to 2t erasures, which moves the capacity the failure rule uses | none |

The upper six rows describe the code and the lower nine the impairment. A row changes a result of this paper only through the column “what it changes”. The two rows whose setting here is a limitation, error values and frame boundary, are discussed in Sections VII-C and IX.

## *S10. The Retained Suite With What Each Metric Measures*

The retained suite of Section VIII-G, ordered by $|\rho|$, with the role of each metric, the quantity it measures, and the metric it is read alongside.

TABLE S6: The Retained Suite, With the Metric Each Is Read Alongside

| Metric | $\lvert\rho\rvert$ | Cell | Role | What it measures | Read alongside |
|---|---|---|---|---|---|
| $\Delta_G$ | 0.924 | a post., n | PRIMARY, post-campaign | Gini coefficient of the realized error vector after deinterleaving | $\eta_{ES}$, $S_{ECC}$ |
| $\eta_{ES}$ | 0.924 | a post., n | corroborating | error-spread efficiency of the realized error vector | $\Delta_G$ |
| giniLoad | 0.898 | a priori, n | PRIMARY, design | evenness of the load a burst of B would place on the K codewords, over every start position, counting those it spares | meanMaxCW, maxErrCW |
| esLoad | 0.881 | a priori, n | corroborating | expected fraction of the codewords a burst of B would touch, averaged over every start position | $\eta_{ES}$, (design-time counterpart) |
| excessLoad | 0.872 | a priori, (n,t) | PRIMARY, design, capacity-aware; complementary to giniLoad | mean share of the errors of a burst that lands beyond the capacity of the codeword it reaches, over every start position and the burst set $\mathcal{B}$ | overT, which it grades; $B_{guar}$ |
| meanMaxCW | 0.862 | a priori, n | corroborating | mean over start positions of the worst codeword load | giniLoad |
| $S_{ECC}$ | 0.841 | a post., (n,t) | complementary to $\Delta_G$ | margin between the realized per-codeword load and the capacity t | $\Delta_G$, which cannot express capacity |
| $\Delta_{BS}$ | 0.817 | a post., n | corroborating, cell means only | burst-spread of the realized error pattern | $\Delta_G$ |
| overT | 0.751 | a priori, (n,t) | retained with its spread; the indicator excessLoad grades | fraction of start positions at which some codeword exceeds t: the rate at which the declared burst defeats the code | excessLoad, with its spread |
| maxErrCW | 0.720 | a priori, n | corroborating | largest codeword load over all starts: a bound, not an average | meanMaxCW |
| $\eta_{sep}$ | 0.676 | a priori, agn. | PRIMARY where the code is unknown | mean separation of originally adjacent symbols over its maximum | giniLoad, where the code is known |
| $B_{guar}$ | 0.521 | a priori, (n,t) | corroborating; a guarantee where excessLoad is an average | longest burst for which no codeword can exceed t at any start position: a guarantee, not a rate | excessLoad, states the same concern as an average |
| $sep_{min}$ | 0.455 | a priori, agn. | corroborating | minimum separation of originally adjacent symbols | $\eta_{sep}$, whose mean it bounds below |

| **Metric** | **$|\rho|$** | **Cell** | **Role** | **What it measures** | Read alongside |
|---|---|---|---|---|---|
| CR, BE | — | outcome | reported always | the two additive parts of the composite: recovery gain and rate cost | each other, before the ranking is read |

Ordered by $|\rho|$, the within-length rank association of Table III; the role column gives the stage at which each metric is available, and a design-time metric does not replace a post-campaign one at any $|\rho|$. Every metric recommended in Table III appears here with the metric it is read alongside. No entry has an absolute scale: every load statistic depends on N, B and n, and $\eta_{sep}$ on N, so a value is read within the identity-to-random bracket of Fig. S2.

## *S11. Figures, Procedure and Findings in Full*

Figures S1 and S2, the eight steps of the test procedure of Section X in full, and two methodological findings of Section IX.

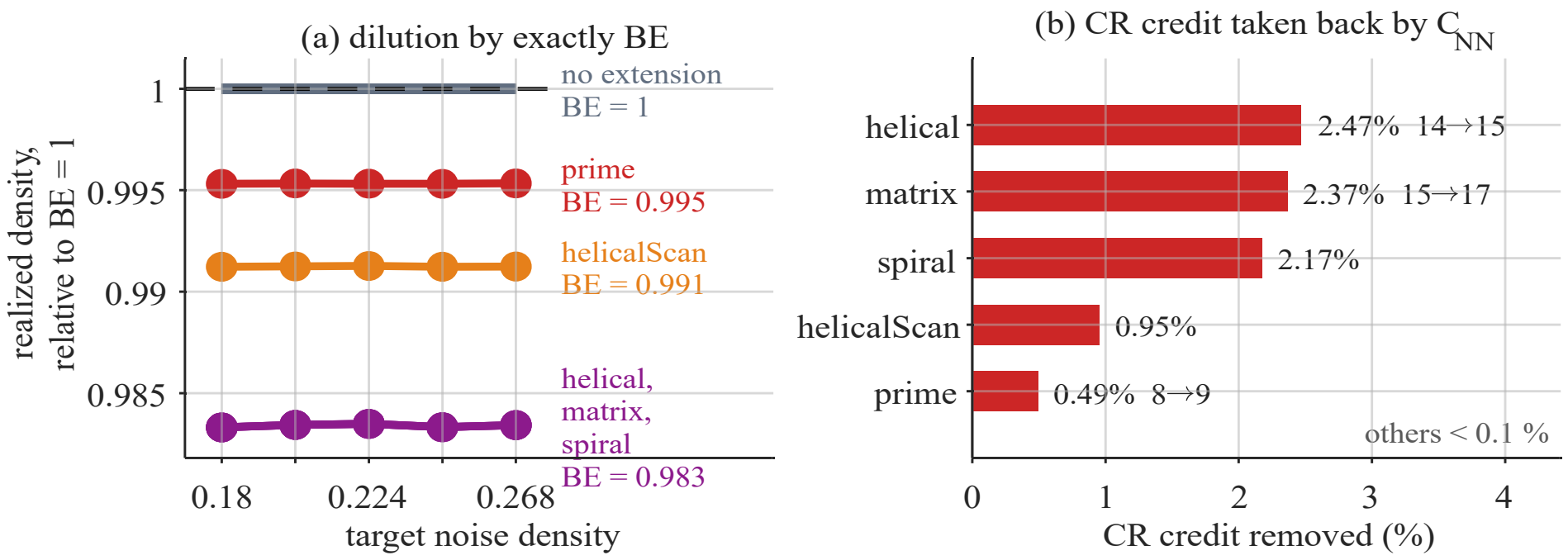

Fig. S1. (a) Realized error density relative to the unextended methods of the same trial, per noise bin (multi-burst regime, common grid). (b) The CR credit $C_{NN}$ removes, per method: per trial the share $1 - BE_j$ (Lemma 1), shown as a ratio of mean CR, which weights trials by their CR (Section VI-B).

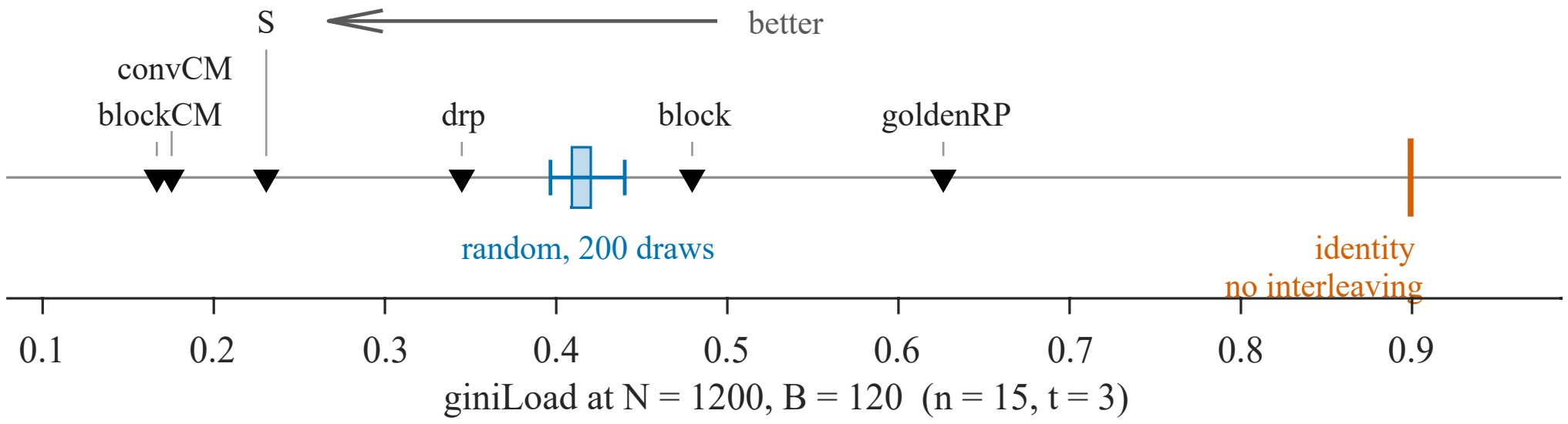

Fig. S2. The reading bracket of Section S12 for one design-time metric at fixed N and B: the identity permutation, the interquartile range and extremes of 200 random permutations, and six methods. Smaller is better for every load statistic except esLoad.

Test procedure of Section X in full.

1. Declare the impairment model first. S1, S2 and S3 of Section III-D fix the impairment shape, the number of interleaving stages, and the code with its error unit; without them, a benchmark cannot say which methods it may rank.

The declaration lists the attributes of Table S5, each of which affects a metric of Section VI or the outcome. Code attributes decide which cells of the taxonomy are defined (n-aware metrics need a codeword partition, (n, t)-aware metrics also an error-count failure rule), and impairment attributes decide what the outcome measures; Table S5 orders them by their effect and gives the setting of this study, identifying the results that may not carry over to a study that differs. The burst scale decides one verdict outright: below the capacity band, $V_{ECC}$ is reconsidered as a candidate primary metric and re-established with C2 to C5 (Section VIII-H).

2. Screen the method structurally, from the permutation alone: compute the widest closed block and the reach at two lengths, and check that the permutation acts on the error unit of the code. A method failing A1 or A2 is reported out of scope with the structural reason, neither ranked nor dropped (Section III-D).

3. *Record the provenance of every parameter before running anything*, asking in order whether there is a published value at this length, a rule, a search with a published criterion, or none; the answer gives the tier (Section III-B, Table I). A result with any BD parameter carries that label and is not quoted for the published method.

4. Fix the design and, with it, the standardization set. Lengths, burst regimes, noise levels and replicates are declared together, and the realized noise is checked against its label in every bin, since pairing balances even a mask that ignores its target (Section VII-B); the standardization set of a composite is part of the declaration (Section VIII-F).

5. Compute the attainable-p floor before collecting data: a two-sided exact sign test over k conditions cannot give a raw p below $2 \cdot 2^{-k}$, and correction multiplies it by the family size (Section VII-C). If the intended level is out of reach, enlarge k or name a smaller primary family in advance; at k = 8 this is a Holm family of at most six, chosen by the design class.

6. *Block the design and verify the blocking against the data.* Every method sees the same burst mask within a trial, and a trial failing for one method is voided for all; sharing the substituted error values also removes a zero-mean term from each paired difference (Section VII-C). Pairing is verified on a column identical across methods, not on row order (Section S4, H2).

7. Evaluate each design metric at the burst length Table III names for it, chosen off the reported grid (Section VIII-C): giniLoad on its plateau from 8n, esLoad and overT at 12n, the two codeword-load statistics at 24n, and excessLoad as its mean over $\mathcal{B} = n \cdot \{1, 2, 4, 8, 12, 16, 24\}$, every B scored on the common support $N > \max B$. When the burst length is unknown, read the metric over its plateau (8n to 24n for giniLoad) and keep a ranking only if it holds across it.

8. Correlate at the cell level within length, since a pooled per-trial correlation answers a different question (Section VIII-B), and report the per-length spread with every coefficient. Before correlating, confirm that each metric takes more than one value across methods at a fixed length; otherwise it cannot measure the permutation.

*A channel is verified at the symbol, not at the mask.* Two such defects arose in the further campaigns, and neither changed a count the checks of Section S4 read: with a message alphabet smaller than the field of the code, adding the error value modulo the alphabet also altered parity symbols outside the burst, and a per-trial metric taken from the mother code of the shortened RS (24, 16) partitioned the frame into 31-symbol words while the decoder used 24. Both were found from implausible values, and both campaigns were rerun; the harness now stops a trial in which a symbol changes outside the mask or the metric code differs from the simulated one.

*Timing inside a Monte Carlo sweep cannot support a complexity claim*: served from a precomputed table, a permutation costs one lookup. Construction cost is therefore measured with the table disabled, as the median of 21 repetitions, and reported by fitted exponents: twenty of the 23 in-scope constructions complete at every length from $N = 10^3$ to $10^5$, with exponents of 0.69–1.45. The other three search for their parameters: the QPP search of turbo exceeds the 2 s per-call budget from $N = 7743$, drp is timed on the evaluation grid only (exponent 1.58), and srandom does not terminate at $N = 59{,}948$, a ceiling and not a cost. A domain restriction, as for ARP, is a limit of another kind: it cannot be paid at all.

## *S12. Reading Guide*

How the retained metrics of Section VIII-G are read together: the split of the composite, the reference bracket, and the joint readings of Table S7. Section X of the article summarizes it.

Each retained metric is read alongside the metric Table S6 names for it, and the composite through its two terms before any order is read from it: by (4), the mean RES of a method splits into two additive parts ($wCR \cdot CRz + wBE \cdot BEz$) with no estimation. For three of the five frame-extending methods, about four-fifths of the negative composite is the rate term, which a single number would report as a spreading failure; a benchmark reporting a weighted composite should report the same split.

A value is read against two references computed at the same N and B: the identity permutation, the near-worst here because it confines a burst to $\lceil B/n \rceil$ or $\lceil B/n \rceil + 1$ codewords, and a uniformly random permutation (Fig. S2). Dispersion alone does not establish sufficiency: the block interleaver keeps every codeword within t at every start position (Table S1) yet has a worse giniLoad than the random median, because it confines the burst to fewer codewords, each within capacity, whereas blockCM outperforms every random draw by loading all codewords evenly within t. giniLoad is therefore read alongside overT or maxErrCW (Table S7).

An absolute value is a function of its grid, so two studies can compare bracket positions but not values, provided each reports its bracket; transfer of a bracket position across (N, B, n) is untested, since Section VIII-H tests associations, not values. Design-time metrics should be published in this form.

*Joint readings.* The suite is built so that pairs of metrics disagree in ways that identify the cause.

*Limits of the guide.* The guide applies to interleavers admitted by the screen of Section III-D, under contiguous bursts, one interleaving stage, and one block code of known (n, t) with hard-decision decoding, where the per-codeword error count decides failure.

TABLE S7: JOINT READINGS: WHAT A COMBINATION OF METRIC VALUES LICENSES

| Observed together | What it means | What it licenses | What to do |
|---|---|---|---|
| giniLoad good (low), maxErrCW poor | the load is even on average and concentrated at a few start offsets | a worst-case vulnerability wherever the burst start can fall on those offsets | trust the bound; inspect the offsets attaining it before accepting the design |
| $\eta_{sep}$ high, giniLoad poor (high) | symbols are separated evenly but not in alignment with codeword boundaries | the code sees no benefit from the separation | re-tune against n, not against distance alone |
| giniLoad good (low), $S_{ECC}$ poor | errors are spread evenly and still exceed the correction capacity | the assumed burst load is likely to exceed what redistribution alone can absorb | check overT and maxErrCW; if failure is unavoidable at this load, change n or t, or reduce the burst assumption |
| $\Delta_G$ high, $\Delta_{BS}$ low | the load is even across all codewords, but uneven among the codewords the burst reached | the two read different parts of the load vector: $\Delta_G$ counts the codewords left untouched, $\Delta_{BS}$ only those reached | check realized burst statistics against the regime declared |
| CR competitive, $BE < 1$ | the method recovers well and pays for frame extension | a rate cost, not a spreading failure | report the CR and BE terms separately (Section X) |
| $\lvert\rho\rvert$ high, per-length IQR wide | the average summarizes disagreement between lengths | no stable association to quote | report stratified by length, or not at all |
| passes C2, D at or $< 1$ | between-method variance does not exceed within-cell variance | a single realization is unlikely to separate the methods ranked | add replicates before reading it, or drop it |
| association over the field, absent within a subgroup | the association is a contrast between subgroups | the metric reports a nuisance variable the target already contains | withdraw it, as $U_{ECC}$ is withdrawn in Section VIII-F |
| overT flat while giniLoad moves | the threshold statistic has saturated | B is too long for overT at this code | reduce B for overT; giniLoad’s plateau does not transfer to it |

| Observed together | What it means | What it licenses | What to do |
| --- | --- | --- | --- |
| design metrics good, campaign CR poor | the permutation spreads well, and the method still fails | admissibility, regime fidelity, the implementation or the decoder assumptions need checking | run the structural screen, then check regime fidelity and the decoder path, before suspecting the metrics |
| good at one N, poor at another | the property is length-dependent | a single number would average a real effect away | stratify, and check how the code divides N at each length |
| two metrics of one cell disagree | the cell has a declared primary; this is not a tie | evidence about the realization, not about either metric | read the primary; use the corroborating value to flag extremal behavior it does not summarize |
| mean metrics best, floored share high | the method is excellent until the mean load passes t, then every codeword fails at once | a bimodal outcome that a mean hides | report the share of floored trials and the result without the floor (Section IX) |

Each row is a combination that occurs in this study or follows from the criteria of Section V. A disagreement is a statement about the permutation or the design, not a defect in either measurement, and it is not resolved by discarding one of the two metrics.